\documentclass[fleqn,usenatbib]{mnras}

\usepackage{newtxtext,newtxmath}

\usepackage[T1]{fontenc}

\DeclareRobustCommand{\VAN}[3]{#2}
\let\VANthebibliography\thebibliography
\def\thebibliography{\DeclareRobustCommand{\VAN}[3]{##3}\VANthebibliography}

\usepackage{graphicx}	
\usepackage{amsmath}	
\usepackage{comment}

\newcommand{\code}[1]{\texttt{#1}}
\newcommand{\Teff}{$T_{\mathrm{eff}}$}
\newcommand{\logg}{$\log(\mathrm{g})$}
\newcommand{\vbroad}{$v_{\mathrm{broad}}$}
\newcommand{\vrad}{$v_{\mathrm{rad}}$}
\newcommand{\rvs}{$\Delta_{\mathrm{RV}}$}
\newcommand{\deltaruwe}{$\Delta_{\mathrm{RUWE}}$}
\newcommand{\sproc}{\textit{s}-process}
\newcommand{\rproc}{\textit{r}-process}
\newcommand{\iproc}{\textit{i}-process}
\newcommand{\MSun}{$\mathrm{M}_{\odot}$}

\newcommand{\sigmc}{$\sigma_{\mathrm{MC}}$}
\title[Not all Ba-rich stars are binaries]{Not all Ba-rich stars are binaries: The many origins of barium enhancement in GALAH DR3}

\author[Masegian et al.]{
Alexandra Masegian,$^{1,2}$
Melissa K. Ness,$^{3}$\thanks{E-mail: mkness@gmail.com}
Amanda I. Karakas$^{4}$, 
Zara Osborn$^{4}$,
and Sven Buder$^{3}$
\\
$^{1}$Department of Astronomy \& Astrophysics, Columbia University, New York, NY 10027, USA\\
$^{2}$Department of Astrophysics, American Museum of Natural History, New York, NY 10024, USA\\
$^{3}$Research School of Astronomy \& Astrophysics, Australian National University, Canberra, ACT 2611, Australia\\
$^{4}$School of Physics and Astronomy, Monash University, Clayton, Victoria 3800, Australia
}

\date{Accepted XXX. Received YYY; in original form ZZZ}

\pubyear{\the\year{}}

\begin{document}
\label{firstpage}
\pagerange{\pageref{firstpage}--\pageref{lastpage}}
\maketitle

\begin{abstract}
Barium (Ba) is primarily produced by the \textit{s}-process in asymptotic giant branch (AGB) stars, yet some main sequence (MS) and red giant branch (RGB) stars are anomalously Ba-enhanced. Their enrichment is usually attributed to mass transfer from an AGB companion, but other mechanisms, such as radiative levitation, also contribute. Large spectroscopic surveys now enable population studies of Ba-rich stars, but samples are usually defined with fixed abundance thresholds, obscuring how contributions of each mechanism vary with [Ba/Fe]. We instead treat Ba enhancement as a continuum. From GALAH DR3, we select 105,685 Ba-rich stars ([Ba/Fe]~$> 0.1$) and match each to a set of Ba-normal doppelgangers ($-0.5 <$~[Ba/Fe]~$< 0.1$) with similar data quality, stellar parameters, metallicity, and $\alpha$-abundances. We then compare the binarity, rotation, abundances, and UV--optical colors of the two populations as a function of [Ba/Fe] and evolutionary state. Above [Ba/Fe]~$\approx 0.6$, RGB and cool MS Ba-rich stars show a binary excess and coherent neutron-capture enhancement, as expected from mass transfer. Hot MS Ba-rich stars rotate more slowly and are depleted in O, Ca, and Sc, consistent with radiative levitation. At $0.3 \lesssim$~[Ba/Fe]~$\lesssim 0.6$, RGB and cool MS Ba-rich stars show no binary excess and little neutron-capture enhancement beyond Ba and Y. Instead, they exhibit an excess of fast rotators, enhanced Li, and bluer UV--optical colors, which are most consistent with spurious Ba enhancement from chromospheric activity. Active stars may therefore be a major, underappreciated contaminant at intermediate [Ba/Fe].
\end{abstract}





\section{Introduction} \label{sec:intro}

Barium (Ba) is primarily produced by the slow neutron capture process (\sproc) in asymptotic giant branch (AGB) stars. Late-stage AGB stars undergo phases of rapid nuclear fusion known as thermal pulses, during which \sproc- and carbon-rich material is dredged up to the surface. This enriched material is then released into the interstellar medium as the AGB star loses its envelope through strong stellar winds. Galactic chemical evolution models show that birth abundances of [Ba/Fe] can range from about $-0.2$ to $+0.3$ dex at metallicities of $-2 \leq$~[Fe/H]~$\leq 0$ \citep{kobayashi2020}, which aligns with the abundances observed in solar twins \citep{nissen2016, bedell2018, spina2018} and open clusters \citep{magrini2018}. However, a small fraction of main sequence (MS) and red giant branch (RGB) stars are observed to be anomalously Ba-enhanced \citep[e.g.,][]{bidelman1951, warner1965, decastro2016, jorissen2019}. 

The most commonly invoked mechanism to produce these stars is binary mass transfer \citep{mcclure1980, mcclure1983, boffin1988, han1995}. In this scenario, a star accretes \sproc-rich material ejected by an AGB companion, which later evolves into a white dwarf (WD). Stars enriched through this channel should therefore show enhancement not only in Ba, but also in other elements produced by AGB stars \citep{karakas2016, karakas2018}. They should also have WD companions \citep{mcclure1990}, though in practice such companions are often difficult to detect given their low luminosities \citep[see, however,][]{bohmvitense1980, bohmvitense2000, gray2011}. Stars with these properties are referred to as \textit{barium stars}. Their degree of \sproc~enhancement is expected to vary with the mass and metallicity of the AGB progenitor, which affect the amount of \sproc~elements produced \citep{karakas2016, karakas2018}, and potentially also with the orbital parameters of the system, which affect how much mass can be accreted \citep{boffin1988, krynski2025}. Reflecting this diversity, barium stars are often divided into \textit{mild} and \textit{strong} categories depending on how enhanced they appear \citep{warner1965, jorissen1998, jorissen2019}. 

Radial velocity (RV) studies have confirmed that many barium stars are in binaries \citep[e.g.,][]{mcclure1980, mcclure1983, jorissen1998}, and UV excess searches have directly detected hot WD companions in a few systems \citep{bohmvitense2000, gray2011}. Long-term RV monitoring campaigns have produced full orbital solutions for several dozen barium stars, with periods ranging from $\approx$100 days to several decades \citep{jorissen2019, escorza2019, escorza2023}. Most of these orbits are eccentric, which is in tension with theoretical expectations of tidal circularization during the AGB phase \citep[see e.g.][]{pols2003, escorza2020, krynski2025}. Barium stars with weaker \sproc~enhancement also tend to have longer orbital periods \citep{jorissen1998, jorissen2019}, suggesting that the degree of enhancement may depend on the separation of the binary.

Similar systems have also been found in Gaia DR3, which provides astrometric orbits for a large population of MS+WD binaries \citep{shahaf2024}. Most of these systems have separations of $\approx$1 AU, and many are on moderately eccentric orbits \citep{shahaf2024, hallakoun2024}. Follow-up spectroscopy has identified several dozen systems where the MS star is enhanced in \sproc~elements \citep{rekhi2024, rekhi2026, yamaguchi2026}, suggesting a past mass-transfer history. Interestingly, the Ba abundances of these systems are correlated with WD mass and metallicity, but not with orbital parameters as in the RV-selected systems. \citep{rekhi2024, yamaguchi2026}. Whether the degree of Ba enhancement depends on orbital properties therefore remains an open question.

The relationship between barium stars at different evolutionary states is also unclear. In the standard theoretical picture, most barium stars are polluted while on the MS and retain their enhancement as they evolve into giants \citep{bohmvitense2000, north2000, escorza2023}. However, known samples contain far more barium giants than dwarfs, despite the much longer duration of the MS phase. Barium dwarfs are also systematically less massive than barium giants, which is difficult to explain if the two populations are evolutionarily linked \citep{escorza2019, rekhi2026}. Although both discrepancies are usually attributed to observational biases, this explanation remains uncertain.

A second mechanism that can produce Ba enhancement in pre-AGB stars is internal element transport. Gravity usually causes the heavy elements a star was born with to settle toward its interior. However, radiation pressure can compete with gravitational settling in stars with stable radiative envelopes, pushing certain elements up to the stellar surface in a process known as \textit{radiative levitation} \citep{michaud1970}. Models have shown that radiative levitation can enhance the surface Ba abundances of intermediate-mass stars by up to three orders of magnitude \citep{ghazaryan2018, xiang2020}. In general, this mechanism is expected to enhance the abundances of iron-peak and neutron-capture elements, and deplete the abundances of lighter elements such as C, Ca, and Sc. A and F type stars with these characteristics, nicknamed Am/Fm stars after their unusually strong metal lines, have been known since the 1940s \citep{titus1940, roman1948, conti1970}. These stars tend to rotate more slowly than chemically-normal stars, which aligns with the theoretical expectation that rotationally-induced mixing would erase their abundance anomalies \citep{michaud1970, charbonneau1991, abt1995}. 

The recent advent of large spectroscopic surveys has made it possible to study Ba-rich stars as populations rather than as individual objects. Surveys such as LAMOST \citep{cui2012, zhao2012}, APOGEE \citep{majewski2017}, and GALAH \citep{desilva2015} provide abundances for dozens of elements in hundreds of thousands of stars, and several recent studies have leveraged these datasets to assemble large samples of Ba-rich stars. \citet{rekhi2024} cross-matched Gaia MS+WD binaries above with GALAH DR3, identifying 26 Ba-enhanced systems. \citet{levine2026} examined $\approx$3000 stars in GALAH DR3 with [Ba/Fe]~$> 1.0$, finding evidence for both mass transfer and radiative levitation among them. In GALAH DR4, \citet{yang2026} identified 486 candidate barium stars based on their Ba and La abundances. \citet{escorza2026} separately identified 1059 candidates using four \sproc~elements, with thresholds calibrated against high-resolution spectra of a validation sample. In LAMOST, \citet{xiang2020} identified $\approx$15,000 hot, metal-rich stars with [Ba/Fe]~$> 1.0$ that show signatures of radiative levitation. Focusing on cooler stars in the same catalog, \citet{zhang2023} found that about one-third of $\approx$8500 Ba-enhanced dwarfs and subgiants show signatures of mass transfer. However, almost all of these studies adopt fixed thresholds in [Ba/Fe] or [s/Fe] to define their samples. As a result, they cannot determine how the contributions of different enrichment mechanisms change with the degree of Ba enhancement, or at what level of enhancement each mechanism begins to dominate.

In this work, we instead treat Ba enhancement as a continuum. From GALAH DR3, we select $\approx$105,000 stars with [Ba/Fe]~$> 0.1$, well below the thresholds typically used to identify barium stars. We compare each Ba-rich star to a set of Ba-normal stars with similar stellar parameters, metallicity, $\alpha$-abundances, and data quality. We perform this comparison as a function of [Ba/Fe] for three evolutionary states, using binarity indicators from Gaia, rotation rates and elemental abundances from GALAH, and UV photometry from GALEX. By comparing the differences we observe with the signatures expected from each enrichment mechanism, we aim to determine which mechanisms contribute to the Ba-rich population at each level of Ba enhancement.

Throughout this paper, we use two very similar terms with different meanings: barium stars and Ba-rich stars. In the astronomical literature, \textit{barium stars} are a class of objects almost universally assumed to be the products of mass transfer from an AGB companion. We wish to avoid this assumption, partially because the data we use for our analysis does not allow for confirmation of binarity for a given source, and partially because we are interested in probing \textit{all} mechanisms of Ba enrichment. We therefore refer to our objects of interest as \textit{Ba-rich stars}: stars that became enhanced in barium after birth by either intrinsic or extrinsic mechanisms. However, when discussing results from the literature that involve confirmed mass transfer from an AGB companion, we intentionally use the term \textit{barium stars} to maintain continuity with previous work.

This paper is organized as follows. We present the data used for our analysis in Section \ref{sec:data}, and describe our matched-sample construction and Monte Carlo analysis procedures in Section \ref{sec:methods}. We present our findings from comparing the properties of our Ba-rich and doppelganger samples in Section \ref{sec:results}: Gaia RUWE in \ref{sec:results:ruwe}, RV scatter in \ref{sec:results:rvs}, stellar rotation in \ref{sec:results:vbroad}, elemental abundances in \ref{sec:results:elements}, and UV--optical colors in \ref{sec:results:uvex}. In Section \ref{sec:discussion}, we interpret these results in terms of the enrichment mechanisms described above, considering each evolutionary state and [Ba/Fe] regime separately. Finally, we summarize our main findings in Section \ref{sec:conclusions}.


\section{Data} \label{sec:data}

\subsection{GALAH} \label{sec:data:galah}

GALAH (GALactic Archaeology with HERMES, \citealt{desilva2015}) is a spectroscopic survey of the southern sky conducted with the High Efficiency and Resolution Multi-Element Spectrograph (HERMES, \citealt{sheinis2015}), mounted on the 3.9m Anglo-Australian Telescope in New South Wales, Australia. HERMES is a high-resolution (R $\approx$ 28,000), multi-object spectrograph that provides coverage in four wavelength bands: 4713--4903, 5648--5873, 6478--6737, and 7585--7887 \AA. The main GALAH survey is magnitude-limited, targeting stars with $12<V_{JK}<14$, $\delta < +10^\circ$, and $|b| > 10^\circ$, though later data releases also include stars from extension programs with different selection functions (see Section 2.1 of \citealt{buder2021} for details). 

In this work, we use the third data release \citep[GALAH DR3;][]{buder2021}, which includes 678,423 spectra of 588,571 unique stars. Although the fourth GALAH data release \citep[DR4;][]{buder2025} is also available, the GALAH team cautions that DR4 is unreliable for chemically peculiar and strongly-enhanced stars \citep[see Sections 8.3.1 and 8.3.4 of][]{buder2025}. Unlike DR3, where stellar parameters and abundances were measured individually for each star, the DR4 values were derived using neural networks trained on synthetic spectra. Within each training bin, abundances were sampled randomly and independently over limited ranges. Many of the Ba-rich stars we are interested in either lie beyond these ranges or show correlated neutron-capture abundances that the training sets do not represent, which likely results in poorer performance than DR3. We therefore adopt DR3 for this work, accepting a smaller sample in exchange for more reliable abundances in the regime of interest.

For each star, GALAH DR3 provides reduced one-dimensional spectra, stellar parameters, radial velocities, and up to 31 elemental abundances. Crucially for this work, the catalog includes 12 neutron-capture elements (Rb, Sr, Y, Zr, Mo, Ru, Ba, La, Ce, Nd, Sm, and Eu), which can be used to both identify and study the formation mechanisms of Ba-rich stars. Abundances and stellar parameters, including effective temperature \Teff, surface gravity \logg, metallicity [Fe/H], broadening velocity \vbroad, and radial velocity (RV) \vrad, were derived using Spectroscopy Made Easy (SME), a radiative transfer and spectral synthesis code. GALAH DR3 also provides additional stellar properties, including ages, masses, distances, and bolometric luminosities, that were inferred using the BSTEP code \citep[Bayesian Stellar Parameter Estimation,][]{sharma2018}. We refer to \citet{buder2021} for a detailed description of the GALAH DR3 reduction, analysis pipeline, and parameter and abundance determination. 

\subsection{Gaia} \label{sec:data:gaia}

We supplement our analysis with information from Gaia DR3 \citep{gaiadr3}, which provides astrometric, photometric, and spectroscopic measurements for millions of Milky Way stars. This information is primarily used to search for signatures of binarity among Ba-rich stars. Specifically, we use the renormalized unit weight error (RUWE) parameter to identify possible astrometric binaries, and we compare GALAH and Gaia RVs to search for RV variability. 

To match sources between the two surveys, we use the Gaia DR3 source identifiers included in the \code{main\_allstar\_v2} table of GALAH DR3. The vast majority of GALAH DR3 sources have a unique Gaia DR3 counterpart; only 107 sources, corresponding to 0.02\% of the GALAH catalog, fail to match and are removed from our analysis. Among the remaining sources, 99.83\% have valid Gaia astrometric solutions. We retain the stars without valid astrometric solutions in our parent sample, but exclude them from any analyses requiring Gaia astrometry.

\subsection{GALEX} \label{sec:data:galex}

We also supplement our analysis with ultraviolet (UV) photometry from the Galaxy Evolution Explorer \citep[GALEX][]{martin2005, morrissey2007}. GALEX was a space-based NASA mission tasked with surveying the sky in two ultraviolet bands: the far-UV (FUV; $\lambda_{\rm eff} \approx 1528$~\AA) and near-UV (NUV; $\lambda_{\rm eff} \approx 2310$~\AA). Although the satellite was decommissioned in 2013, the data collected during its various imaging surveys remains the most extensive resource available for large-scale stellar studies in the UV. In this work, we use GALEX photometry to search for evidence of white dwarf companions orbiting our Ba-rich stars, which would support mass transfer from an AGB companion as the enrichment mechanism. 

We use the fov055 version of GUVcat \citep{bianchi2017}, a catalog of 83 million unique UV sources from the GALEX All-Sky Imaging Survey (AIS) covering $\approx$24,790 square degrees to a limiting depth of NUV $\lesssim 20.8$ mag. After applying basic quality cuts to the GALAH DR3 data (see Section \ref{sec:methods:construction}), we crossmatch our high-quality GALAH catalog with GUVcat using a 3" search radius. Approximately half of our GALAH sources (166,343 out of 325,725, or 51\%) match to sources in GUVcat. Only 567 of our GALAH sources ($\approx$0.2\% of the high-quality catalog) match to more than one GUVcat source; in these rare instances, we keep the closest GUVcat source as the match. Sources that failed to match did so for one or more of the following reasons: 
\begin{enumerate}
    \item \textbf{Not observed:} The source falls outside of the $\approx$60\% of the sky that was observed by GALEX.
    \item \textbf{Not detected:} The source was observed, but was not detected at a high enough significance to be included in source catalogs.
    \item \textbf{Not observed in both the NUV and FUV bands:} In order to provide a clean sample for statistical analyses, GUVcat only includes sources for which both the NUV and FUV detectors were exposed. This ensures that missing values represent nondetections rather than different coverage between the two filters. 
    \item \textbf{Flagged:} The source was observed, but its observations were flagged for having large NUV magnitude errors ($\geq0.5$ mag) or lying near the edge of the GALEX field (\code{fov\_radius} $\leq0.55^\circ$), where the quality of the photometry and astrometry is degraded.
\end{enumerate}
Further analysis of the UV properties of these unmatched sources is beyond the scope of this work, so we remove them from our analyses involving UV magnitudes.


\section{Methods} \label{sec:methods}

\subsection{Construction of matched samples} \label{sec:methods:construction}

The main GALAH DR3 catalog includes 588,464 stars with valid astrometric solutions in Gaia DR3 (see Section \ref{sec:data:gaia}). To ensure that the stars used in our analysis have reliable stellar parameters and abundances, we impose the following requirements:
\begin{enumerate}
    \item \textbf{\code{flag\_sp <= 1}}. Values of \code{flag\_sp} greater than zero indicate issues with stellar parameter determination.\footnote{\url{https://www.galah-survey.org/dr3/flags/\#flag_sp}} A value of 1 is assigned to stars with Gaia DR2 RUWE~$> 1.4$, which indicates an "unreliable astrometric solution." Because such unreliable solutions may be caused by the presence of a stellar companion \citep{castroginard2024}, and many Ba-rich stars may be in binary systems, we retain these stars while discarding those with other parameter determination issues (\code{flag\_sp > 1}).
    \item \textbf{\code{flag\_fe\_h == flag\_Mg\_fe == flag\_Ba\_fe == 0}}. A value of 0 for each of these flags indicates "no identified problems with abundance determination" for the given element. We enforce this cut for [Fe/H] and [Mg/Fe] so that we can use these abundances for sample construction, and for [Ba/Fe] given our interest in studying Ba-rich stars. 
    \item \textbf{\code{snr\_c3\_iraf >= 30}}. This cut is recommended as part of the GALAH DR3 best practices\footnote{\url{https://www.galah-survey.org/dr3/using_the_data/\#recommended-flag-values}} to ensure reliable stellar parameters.
    \item \textbf{\code{ebv <= 0.48}}. This cut is recommended in \citet{buder2021} to ensure reliable stellar parameters, as the GALAH pipeline was optimized for low-extinction sources.
    \item \textbf{Non-NaN values for \code{age}, \code{teff}, and \code{logg}}. This cut ensures that every star has valid age, \Teff, and \logg~measurements, which are necessary for our sample construction and subsequent analysis.
    \item \textbf{Errors <= $\mathbf{3\sigma_p}$ for \code{teff}, \code{logg}, \code{fe\_h}, \code{Mg\_fe}, and \code{Ba\_fe}}. Here, $\sigma_p$ is the average GALAH DR3 error for each parameter, calculated from stars that meet all previous criteria. This cut ensures that measurements with large errorbars for our main parameters of interest (\Teff, \logg, [Fe/H], [Mg/Fe], and [Ba/Fe]) are excluded from our analysis. 
\end{enumerate}
325,725 stars satisfy the above conditions, corresponding to roughly 55\% of the original sample. We refer to this sample as the \textit{high-quality catalog} and use it as the basis for all further analysis.

\begin{figure}
    \centering
    \includegraphics[width=\linewidth]{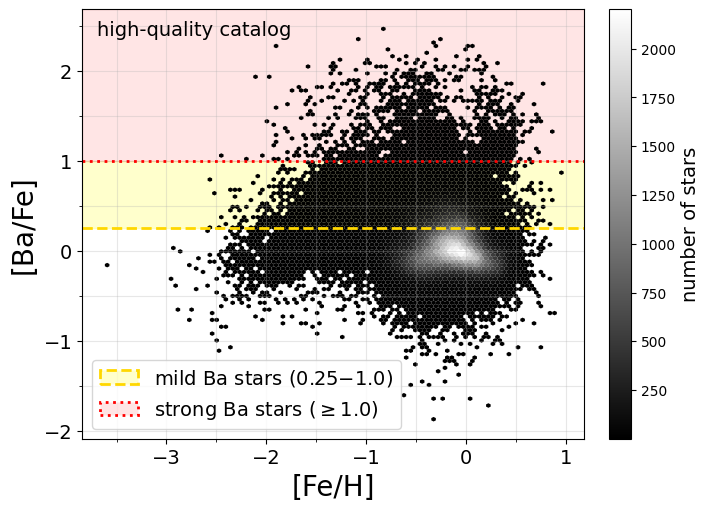}
    \caption{Two-dimensional histogram of the [Fe/H] and [Ba/Fe] abundances of the 325,725 GALAH DR3 stars that make up our high-quality catalog. Regions corresponding to commonly-adopted definitions of mild barium stars ($0.25 \leq$~[Ba/Fe]~$\leq 1.0$) and strong barium stars ([Ba/Fe]~$\geq 1.0$) are highlighted in yellow and red, respectively.}
    \label{fig:hq_feh_bafe}
\end{figure}

The high-quality catalog spans a range of [Ba/Fe] abundances and metallicities (Figure \ref{fig:hq_feh_bafe}). While stars with [Ba/Fe]~$\lesssim 0.3$ are expected outcomes of Galactic chemical evolution (GCE) \citep{delgadomena2017, bedell2018, magrini2018, kobayashi2020}, those with higher [Ba/Fe] abundances are candidates for post-birth enrichment through mechanisms such as radiative levitation or mass transfer from an AGB companion. The thresholds used to identify barium stars vary between studies, but [s/Fe]~$\geq 0.25$ is among the most commonly adopted \citep{decastro2016, vanderswaelmen2017}, and the division between mild and strong barium stars is usually placed at [s/Fe]~$\approx 1.0$ \citep{jorissen1998, jorissen2019}. Because we are interested in studying how properties evolve as a function of Ba enhancement, especially in the transitional regime where other mechanisms begin to dominate over GCE, we choose to adopt a much lower threshold of [Ba/Fe]~$> 0.1$. We use this threshold to define two subsets of the high-quality catalog: the \textit{Ba-rich catalog}, which includes 111,199 stars with [Ba/Fe]~$> 0.1$, and the complementary \textit{Ba-normal catalog}, which includes 213,367 stars with $-0.5 <$~[Ba/Fe]~$< 0.1$.\footnote{The lower boundary for the Ba-normal catalog was chosen arbitrarily to avoid stars that may be anomalously Ba-depleted. Only 1159 stars are excluded as a result of this choice, comprising just 0.5\% of the full sample.} 

For each star in the Ba-rich catalog, we construct a set of \textit{doppelganger} stars from the Ba-normal catalog with similar SNR, \Teff, \logg, [Fe/H], and [Mg/Fe]. These quantities allow us to control for data quality, evolutionary state, and abundances from both core-collapse and thermonuclear supernovae. For a given Ba-rich star $B$, we select doppelgangers using a two-step procedure:

\begin{enumerate}
    \item For each parameter $p \in$ \{\Teff, \logg, [Fe/H], [Mg/Fe]\}, we calculate the one-dimensional distance $D_{p}$ between $B$ and each Ba-normal star $n$,
    \begin{equation}
        D_{p,n} = \frac{\lvert p_B - p_n \rvert}{\sigma_p}, \quad n = 1, \ldots, N
    \end{equation}
    where $p_B$ and $p_n$ are the values of parameter $p$ for $B$ and the $n$th Ba-normal star, $N$ is the total number of stars in the Ba-normal catalog, and $\sigma_p$ is the average error in parameter $p$ over all stars in the high-quality catalog (approximately 61 K in \Teff, 0.18 dex in \logg, 0.07 dex in [Fe/H], and 0.08 dex in [Mg/Fe]). We retain only Ba-normal stars with $D_{p,n} \leq 1$ for all four parameters. This ensures that the chosen doppelganger will be similar to $B$ in every parameter, and that a large difference in one parameter cannot be offset by close agreement in the others.  
    \item If $\mathrm{SNR}_{B} \ge 200$, we discard all Ba-normal stars that do not satisfy $\mathrm{SNR}_n \geq 100$. Otherwise, we discard all Ba-normal stars that do not satisfy $0.5 \leq \frac{\mathrm{SNR}_{B}}{\mathrm{SNR}_{n}} \leq 2$. This ensures that the chosen doppelganger will be similar to $B$ in terms of data quality.
\end{enumerate}
All Ba-normal stars that survive these cuts are considered doppelgangers of $B$. After applying this procedure to the full Ba-rich catalog, 105,685 Ba-rich stars match to at least one doppelganger (referred to henceforth as the \textit{matched catalog}). The remaining 5514 stars, corresponding to 5\% of the original Ba-rich catalog, were discrepant in one or more parameters from all available Ba-normal stars, failing steps (i) and/or (ii) above. These unmatched stars are primarily located in the hot main sequence (\Teff~$> 6500$) and red clump/upper RGB (\logg~$< 3$ and \Teff~$< 5500$) regions of the Kiel diagram. Detailed analysis of their properties is beyond the scope of our work, and we remove them from our analysis. However, we note that an overabundance of unmatched Ba-rich stars on the hot MS is expected if the Ba enhancement was produced by radiative levitation, as this mechanism is also expected to enhance iron-peak elements like Fe and deplete $\alpha$-elements like Mg. Since our matching procedure requires similarity in [Fe/H] and [Mg/Fe], Ba-rich stars that are unusually Mg-depleted and/or Fe-enriched are more likely to go unmatched. We comment on this effect in more detail in Sections \ref{sec:results:elements} and \ref{sec:discussion:hot}. 

We use the term \textit{neighborhood} to refer to the set of doppelgangers that match to a given Ba-rich star. Neighborhoods are not required to be unique, meaning that the same Ba-normal star may be counted as a doppelganger for multiple Ba-rich stars. The size of a Ba-rich star's neighborhood depends primarily on its position in the \Teff--\logg--[Fe/H]--[Mg/Fe] space we use for matching. Among our matched stars, neighborhood sizes range from 1 to $\approx$2500 members, with a median of 110 members. Only 3\% of the sample (2882 stars) have a neighborhood size of 1.

\begin{figure*}
    \centering
    \includegraphics[width=\linewidth]{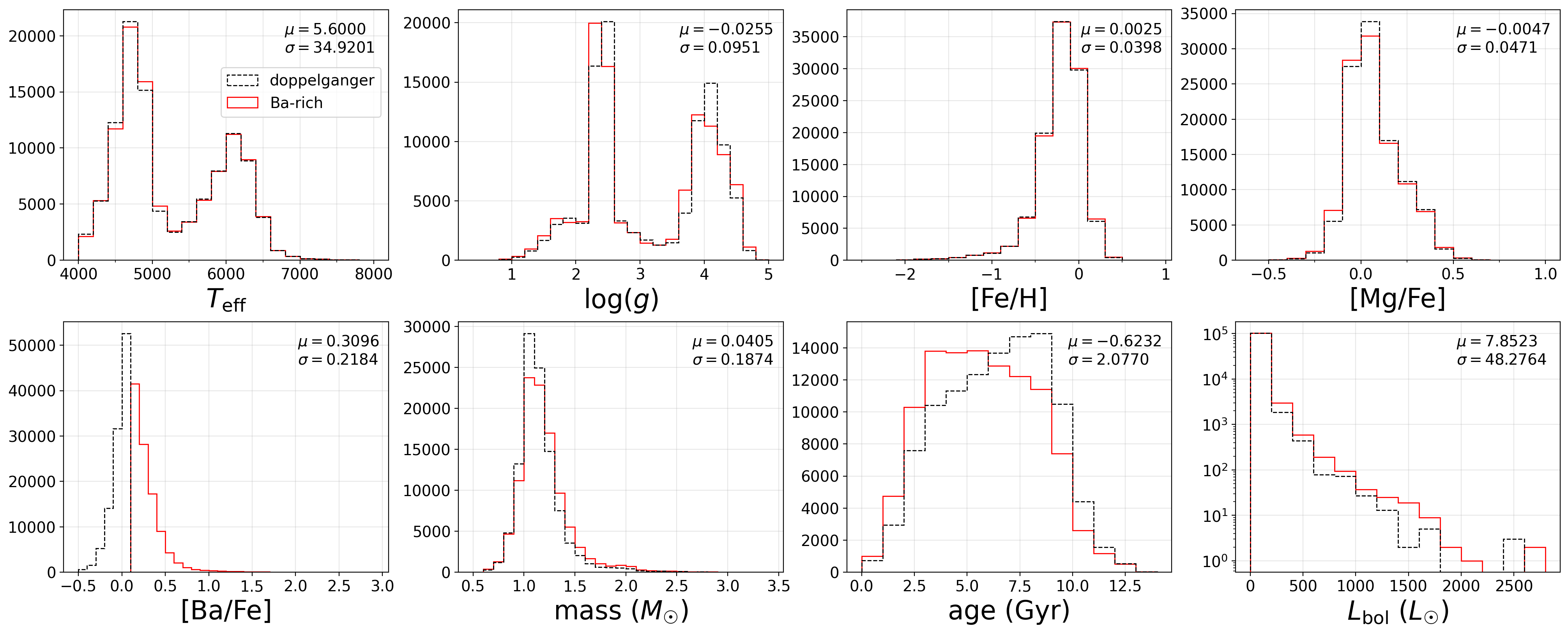}
    \caption{Stellar parameter distributions for the matched Ba-rich catalog (red lines) and a representative realization of the matched doppelgangers (black dashed lines). The top row shows the parameters that were required to match as part of our doppelganger selection process. The first panel of the bottom row shows the difference in [Ba/Fe] between the two samples: as intended, the Ba-rich sample includes only stars with [Ba/Fe]~$> 0.1$, while the doppelganger sample includes only stars with $-0.5 <$~[Ba/Fe]~$< 0.1$. The last three panels of the bottom row show other stellar parameters from GALAH DR3 that were not required to match as part of our doppelganger selection process. The mean ($\mu$) and standard deviation ($\sigma$) of the differences between the Ba-rich stars and their doppelgangers are reported in the upper-right corner of each panel. The samples are matched within our imposed tolerances for all parameters in the top row, and reasonably well-matched despite no imposed tolerances for all parameters in the bottom row, excluding [Ba/Fe]. Note that a small number of stars lie outside of the range shown: 27 and 3 for the mass and bolometric luminosity panels, respectively.}
    \label{fig:bs_dg_param_match}
\end{figure*}

Figure \ref{fig:bs_dg_param_match} summarizes the properties of the matched Ba-rich catalog and a representative doppelganger sample, constructed by drawing one random member from the neighborhood of each Ba-rich star. As intended, the two samples are segregated in [Ba/Fe] space, but show very similar distributions for the parameters included in our matching procedure. The mean difference between each Ba-rich star and its doppelganger is approximately 5.6K in \Teff, $-0.026$ dex in \logg, 0.0025 dex in [Fe/H], and $-0.0046$ dex in [Mg/Fe]. This confirms that the doppelganger sample is an accurate representation of the Ba-rich sample for our main parameters of interest. The two samples also show similar distributions in mass, age, and bolometric luminosity (all taken from the BSTEP values reported in GALAH DR3; see Section \ref{sec:data:galah}), even though these parameters were not explicitly required to match in our procedure. Although Ba-rich stars tend to be slightly more massive, younger, and more luminous than their doppelgangers, these offsets are small compared to the star-to-star scatter in the paired differences. We note that the age difference in particular is an expected outcome of Galactic chemical evolution \citep{delgadomena2017, bedell2018, kobayashi2020}.

Although inspection of the entire matched catalog is infeasible, we visually examined the GALAH spectra of $\approx$1000 stars with [Ba/Fe]~$\geq 1.0$ to verify their high [Ba/Fe] abundances. We compared the Ba-rich spectra to spectra of matched Ba-normal doppelgangers, focusing on the lines used to derive the Ba abundance: Ba\,{\sc ii} 5853 and Ba\,{\sc ii} 6496 \citep{buder2021}. A few stars showed no evidence of Ba enhancement, meaning that both Ba lines were weaker in the purported Ba-rich star than its doppelganger. However, these stars comprised less than 1\% of the subset we examined. We therefore expect contamination from spurious Ba abundances to have a negligible impact on our results.

\begin{figure*}
    \centering
    \includegraphics[width=\linewidth]{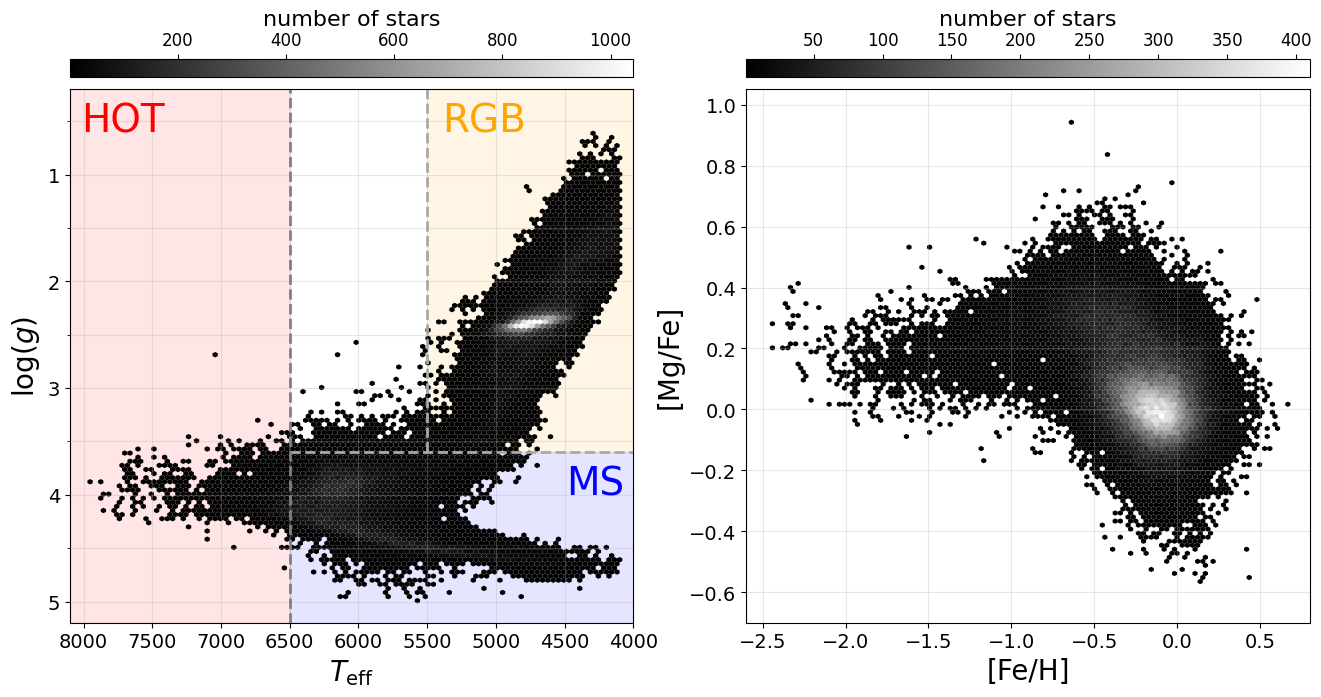}
    \caption{Left: Kiel diagram showing how we divided our matched Ba-rich catalog into three evolutionary-state subsamples. We classify Ba-rich stars with \logg~$< 3.6$ dex and \Teff~$< 5500$ K as red giants (RGB; orange region), stars with \logg~$> 3.6$ dex and \Teff~$< 6500$ K as cool main sequence stars (MS; blue region), and stars with \Teff~$> 6500$ K as hot main sequence stars (HOT; red region). The 942 stars with \logg~$< 3.6$ and $5500 <$ \Teff~$< 6500$, which likely lie on the instability strip, are excluded from these subsamples but included in our analysis of the full sample. Right: Distribution of our matched Ba-rich catalog in [Fe/H] vs [Mg/Fe] space.}
    \label{fig:kiel_abundance}
\end{figure*}

Figure \ref{fig:kiel_abundance} shows the distribution of our matched Ba-rich catalog in both the Kiel diagram (left) and the [Fe/H]--[Mg/Fe] plane (right). In order to study how the properties of Ba-rich stars vary with evolutionary state, we divide the matched catalog into the following three subsamples, denoted as colored regions in the left panel of Figure \ref{fig:kiel_abundance}:
\begin{enumerate}
    \item \textbf{Red giant branch (RGB)}: \logg~$< 3.6$ dex; \Teff~$< 5500$ K
    \item \textbf{Cool main sequence (MS)}: \logg~$> 3.6$ dex; \Teff~$< 6500$ K
    \item \textbf{Hot main sequence (HOT)}: \Teff~$> 6500$ K
\end{enumerate}
Doppelgangers are assumed to belong to the same subsample as the Ba-rich star they represent. We note that these subsamples exclude 942 stars with \logg~$< 3.6$ and $5500 <$ \Teff~$< 6500$ (0.9\% of the matched catalog), which likely lie on the instability strip. However, these stars are still included in our analyses that include the full matched catalog. 

Because our evolutionary-state divisions are based solely on \Teff~and \logg, our RGB subsample may also include asymptotic giant branch (AGB) stars, which occupy the same region of the Kiel diagram and are difficult to separate using spectroscopy alone. AGB stars in the thermally pulsing phase (TP-AGB) produce \sproc~elements intrinsically, so they may disproportionately contaminate our Ba-rich RGB sample even if they make up only a small fraction of the giants in GALAH DR3. To investigate this, we combine MIST isochrones \citep{dotter2016, choi2016, dotter2026, bauer2026} with the AGB yields of \citet{karakas2016, karakas2018}. We find that TP-AGB stars with masses that produce Ba-enhanced ejecta reach \Teff~$\geq 4000$ K, the minimum \Teff~of our RGB stars, only at [Fe/H]~$< 0$ and \logg~$\leq 1.4$. Only 43 of our 754 RGB Ba-rich stars with [Ba/Fe]~$\geq 1.0$ (5.7\%) lie in this region of parameter space, which sets an upper limit on the contamination. We verified that the RGB results presented in Section \ref{sec:results} are unchanged within 1\sigmc~when stars with \logg~$< 1.5$ are removed, indicating that the effects of this contamination are negligible.

Rather than treating Ba-rich stars as a single population defined by a fixed [Ba/Fe] threshold, we aim to examine how observational diagnostics  vary as a function of Ba enhancement. This approach allows us to empirically determine the [Ba/Fe] level at which signatures of binary mass transfer or radiative levitation become significant, and to identify any differences in the Ba enhancement that can be produced by each mechanism. We therefore divide our matched Ba-rich catalog into bins with edges at [Ba/Fe]~=~0.1, 0.15, 0.2, 0.25, 0.3, 0.4, 0.5, 0.6, 0.7, 0.8, 0.9, 1.0, 1.2, 1.5, and 3.0 dex. The bins are more finely spaced at low [Ba/Fe], where the sample is largest, and widen towards high [Ba/Fe] where fewer stars are available. Table \ref{tab:bafe_bin_pops} summarizes the number of stars in each evolutionary state and bin. 

\begin{table}
    \caption{List of [Ba/Fe] bins used in our analysis and the number of stars in each bin. The RGB, MS, and HOT columns report the number of stars belonging to each of our three evolutionary state subsamples. Note that the sum of these three columns might not necessarily equal the value in the "total" column, as our subsamples exclude some stars (see Section \ref{sec:methods:construction}).}
    \label{tab:bafe_bin_pops}
    \centering
    \begin{tabular}{ccccc}
        \hline
        & \multicolumn{4}{c}{number of stars} \\
        {[Ba/Fe]} bin & total & RGB & MS & HOT \\
        \hline
        {[0.10, 0.15)} & 22,974 & 7896 & 14,252 & 754\\
        {[0.15, 0.20)} & 18,554 & 7921 & 9923 & 600\\
        {[0.20, 0.25)} & 15,430 & 8273 & 6649 & 418\\
        {[0.25, 0.30)} & 12,742 & 8117 & 4215 & 319\\
        {[0.30, 0.40)} & 17,253 & 12,609 & 4218 & 260\\
        {[0.40, 0.50)} & 9023 & 7053 & 1626 & 185\\
        {[0.50, 0.60)} & 4309 & 3409 & 686 & 111\\
        {[0.60, 0.70)} & 2025 & 1495 & 386 & 85\\
        {[0.70, 0.80)} & 1001 & 641 & 250 & 77\\
        {[0.80, 0.90)} & 642 & 359 & 208 & 50\\
        {[0.90, 1.00)} & 392 & 213 & 126 & 41\\
        {[1.00, 1.20)} & 597 & 308 & 207 & 71\\
        {[1.20, 1.50)} & 430 & 235 & 146 & 42\\
        {[1.50, 3.00)} & 313 & 211 & 56 & 42\\
        \hline
        all bins & 105,685 & 58,740 & 42,948 & 3055\\
        \hline
    \end{tabular}
\end{table}

\subsection{Procedure for comparing sample properties} \label{sec:methods:comparison}

Having constructed a doppelganger neighborhood for each Ba-rich star, we next compare the properties of the Ba-rich and matched Ba-normal samples. Our goal is to identify observables that differ systematically between the two samples, and to determine at what level of Ba enhancement these differences emerge. For example, if Ba-rich stars are preferentially produced through mass transfer from an AGB companion, we expect that signatures of binarity will be more common among Ba-rich stars than among their doppelgangers. However, this signal may not be present in our lowest [Ba/Fe] bins, where Galactic chemical evolution is expected to contribute strongly to the observed abundance spread. 

In order to account for both the finite size of the Ba-rich sample and the fact that each Ba-rich star may have multiple acceptable doppelgangers, we use a Monte Carlo procedure to perform these comparisons. For each property of interest, we first restrict the sample to Ba-rich stars with valid measurements for that property. We also "trim" each Ba-rich star's neighborhood by removing any doppelgangers that does not have a valid measurement for the same property, and discard any Ba-rich stars that do not have at least one doppelganger remaining after this cut. As a result, the exact number of stars included can differ between properties. The reduction in sample size is negligible for most properties that we consider; exceptions are noted in the relevant subsections of Section \ref{sec:results}.

We begin each Monte Carlo iteration by drawing a sample of Ba-rich stars with replacement from the matched catalog. For each selected Ba-rich star, we then draw one Ba-normal doppelganger at random from its trimmed neighborhood. This produces one realization of a Ba-rich sample and a corresponding Ba-normal comparison sample. We then compare the distributions of the property of interest between the two samples.

The exact statistic used for comparison depends on the property being considered. For properties that are sensitive to outliers, such as RUWE or RV scatter, we compute the fraction of stars above a chosen threshold. Otherwise, we compute the means of the two samples to measure bulk offsets between the distributions. In all cases, we record the statistic for the Ba-rich and doppelganger samples separately, as well as the difference between them, defined as the Ba-rich value minus the doppelganger value. This comparison is performed separately for each evolutionary-state subsample and [Ba/Fe] bin. 

For each property, we conduct a total of $N_{\mathrm{iter}} = 5000$ Monte Carlo iterations. In each trial, we perform two different analyses: one to measure the value of our statistic of interest, in which we do not resample the Ba-rich stars but still draw random doppelgangers, referred to as analysis A; and one to measure the uncertainty on that value, in which we both resample the Ba-rich stars and draw random doppelgangers, referred to as analysis B. We then compute the mean of the recorded values from analysis A, and the standard deviation of the recorded values from analysis B. These quantities are reported in Section \ref{sec:results} as the values and associated uncertainties, respectively, for each of our properties of interest. When discussing the significance of our results, we refer to these uncertainties as \sigmc~to distinguish them from other sources of uncertainty (e.g. measurement errors).


\section{Results} \label{sec:results}

Below, we present the results of our Monte Carlo comparisons between the Ba-rich and doppelganger samples. We analyze five main properties: two binarity indicators (Gaia RUWE, Section \ref{sec:results:ruwe}, and RV scatter, Section \ref{sec:results:rvs}), stellar rotation (Section \ref{sec:results:vbroad}), elemental abundances (Section \ref{sec:results:elements}), and UV excess (Section \ref{sec:results:uvex}). For each property, we describe how the Ba-rich--doppelganger difference varies with [Ba/Fe] in each of our three evolutionary-state subsamples. The physical interpretation of these results is deferred to Section \ref{sec:discussion}.

\subsection{Gaia RUWE} \label{sec:results:ruwe}

Gaia DR3 provides five-parameter astrometric solutions \footnote{2D position (RA and DEC), parallax, and 2D proper motion}
for the vast majority ($>$ 99.9\%) of our matched Ba-rich and doppelganger stars. These solutions are derived by fitting single-star astrometric models to the Gaia data for each source, which consists of a timeseries of photocenter measurements. Each solution is accompanied by the renormalized unit weight error \citep[RUWE;][]{lindegren2021}, a goodness-of-fit statistic that is known to be sensitive to binarity \citep{belokurov2020, penoyre2020, stassun2021, castroginard2024}. If a source is actually a binary or higher-order system, its photocenter motion will be poorly represented by the single-star model due to the orbital motion of the its components, leading to inflated RUWE values. 

The semimajor axis of the photocenter's orbit ($\alpha$) is determined by the luminosities ($L$) and masses ($M$) of the components, as well as their orbital separation ($a$): 
\begin{equation}
    \frac{\alpha}{a} = \left(\frac{M_2}{M_1 + M_2} - \frac{L_2}{L_1 + L_2}\right)
    \label{eq:photocenter}
\end{equation}
From Equation \ref{eq:photocenter}, we see that wider binaries will have larger $\alpha$, as will binaries where the secondary is faint but massive. A larger $\alpha$, in turn, produces a more inflated RUWE value.

Generally, a value of RUWE $\approx$1 is considered a "good" fit, while values greater than 1 indicate a "poor" fit. However, a high RUWE value does not necessarily indicate binarity. Crowding, source variability, and instrumental effects can also produce poor astrometric fits, and the distribution of RUWE values for single sources varies across the sky according to Gaia scanning law. To account for this, \citet{castroginard2024} derived a position-dependent RUWE threshold $\tau_{\mathrm{RUWE}}(\alpha,\delta)$, above which a source is inconsistent with being a single star. We adopt these thresholds, accessed through the \code{GaiaUnlimited} Python package, to identify potential binaries in our matched samples.

For each star $i$, we use the Castro-Ginard et al. threshold at its sky position to define
\begin{equation}
\Delta_{\mathrm{RUWE},i} =
\mathrm{RUWE}_i-\tau_{\mathrm{RUWE}}(\alpha_i,\delta_i).
\label{eq:delta_ruwe}
\end{equation}
A positive \deltaruwe~indicates that the measured RUWE exceeds the local threshold for a single-source solution; in the analysis described below, we flag all such sources as candidate unresolved binaries. Since our standard doppelganger matching procedure does not take sky position or distance into account, using \deltaruwe~instead of RUWE alone puts the two samples on more equal footing for comparison.  

We use our Monte Carlo procedure to compare the \deltaruwe~distributions of the Ba-rich and matched doppelganger samples, adopting the fraction of stars with \deltaruwe~$> 0$ (hereafter $f_{\mathrm{RUWE}}$) as our summary statistic. We run two versions of this analysis. The first uses the standard method of doppelganger selection described in Section \ref{sec:methods:construction}. The second limits the pool of available doppelganger candidates by requiring that the difference in the BSTEP distances of each Ba-rich--doppelganger pair is less than or equal to the average BSTEP distance error across the entire high-quality catalog (0.041 kpc). We choose to implement this additional requirement because RUWE is highly sensitive to distance. At greater distances, the apparent orbital motion of a binary's components is smaller on the sky and thus harder to detect. Since GALAH is a magnitude-limited survey, our evolutionary state subsamples have very different average distances: 2.14, 0.60, and 0.89 kpc for RGB, MS, and HOT stars, respectively, as expected from the typical luminosity of each class. We expect that a more distant population will have a much smaller fraction of stars with \deltaruwe~$> 0$ due to RUWE's reduced sensitivity to binary motion. As long as the Ba-rich and doppelganger samples are matched on distance, this effect should cancel out in our analysis, enabling comparison between the subsamples. 

\begin{figure*}
    \centering
    \includegraphics[width=\linewidth]{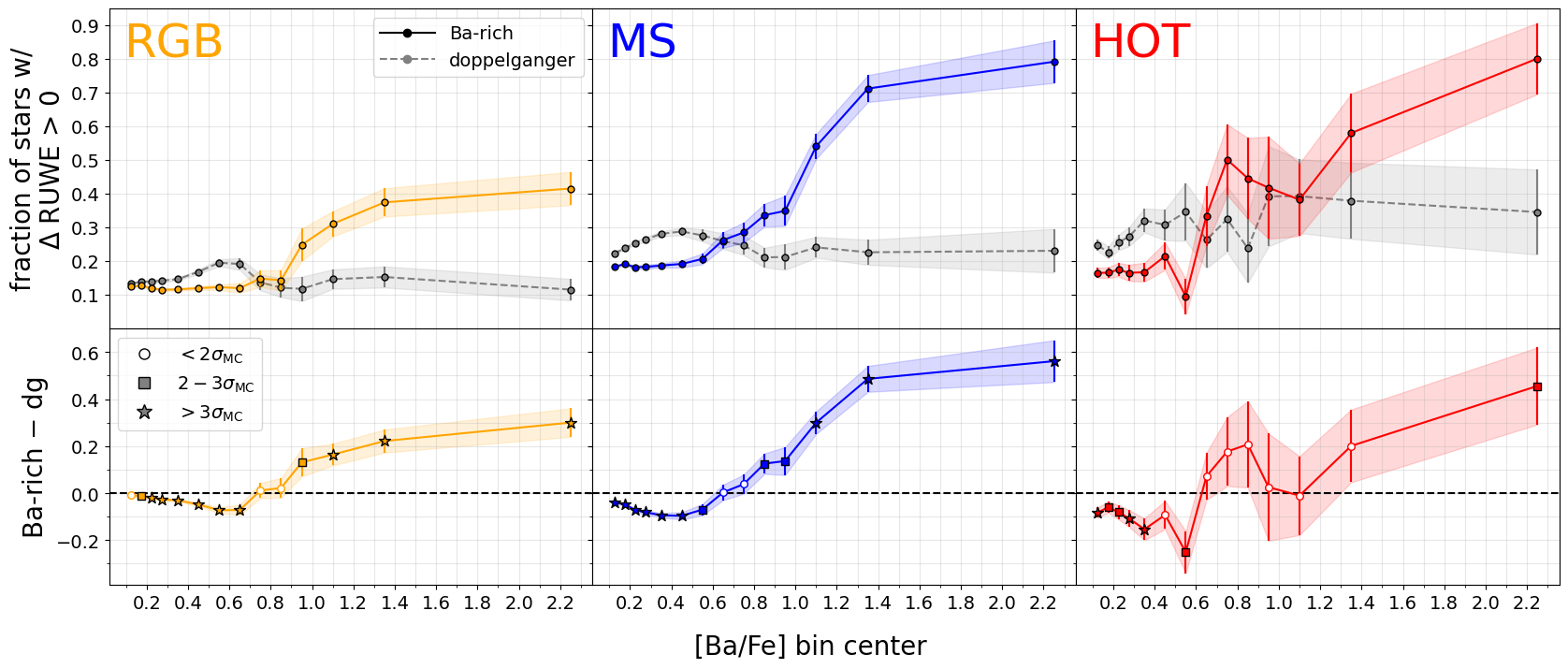}
    \caption{Results from our Monte Carlo analysis of \deltaruwe~(see Equation \ref{eq:delta_ruwe}), using the fraction of stars with \deltaruwe~$>0$ ($f_{\mathrm{RUWE}}$) as our summary statistic. The top row shows $f_{\mathrm{RUWE}}$ for the Ba-rich (colored, solid lines) and doppelganger (grey, dashed lines) samples as as function of [Ba/Fe] bin and evolutionary state. The bottom row shows the Ba-rich $f_{\mathrm{RUWE}}$ minus the doppelganger $f_{\mathrm{RUWE}}$ as a function of the same variables, with different symbols corresponding to different significance levels: open circles, colored squares, and colored stars indicate points that deviate by less than 2\sigmc, between 2\sigmc~and 3\sigmc, and greater than 3\sigmc~from 0, respectively. Across all panels, errorbars and corresponding shaded regions show the \sigmc~value for each measurement. We find strong evidence for an excess of Ba-rich stars with \deltaruwe~$> 0$ (potential binaries) at intermediate-to-high [Ba/Fe] for the RGB and MS subsamples, and weaker evidence for a similar excess in the highest [Ba/Fe] bin for the HOT subsample.}
    \label{fig:mc_ruwe}
\end{figure*}

Figure \ref{fig:mc_ruwe} shows the results of both analyses. Results from the standard procedure are shown in grey, and results from the distance-constrained procedure are shown in color. We focus on the latter in our discussion below. Positive values for the Ba-rich--doppelganger difference indicate that there are more candidate binaries among the Ba-rich sample than the doppelganger sample, while negative values indicate the opposite case.

The RGB and MS Ba-rich stars show clear evidence of a binary excess at high [Ba/Fe]. In both subsamples, the distance-constrained Ba-rich--doppelganger difference is significant at the 3.5--8.8\sigmc~level for all three bins where [Ba/Fe]~$\geq 1.0$. The MS difference first becomes positive at [Ba/Fe]~$=[0.6, 0.7)$, while the RGB difference becomes positive one bin later at [Ba/Fe]~$=[0.7, 0.8)$. These crossing points are quite similar, implying that the RGB and MS Ba-rich stars have similar proportions of binaries with architectures that RUWE is sensitive to. We note that this similarity is most evident in the distance-constrained results; in the results from the standard procedure, the RGB difference becomes positive at [Ba/Fe]~$=[1.0, 1.2)$, 3 bins above the MS crossing point at [Ba/Fe]~$=[0.7, 0.8)$. 

Although the \deltaruwe~signal turns on at similar [Ba/Fe] for both subsamples, the strength of the signal differs. The Ba-rich--doppelganger difference increases steadily from [Ba/Fe]~$=[0.6,0.7)$ onwards in both cases, but the magnitude of the difference is consistently greater for the MS subsample, reaching $+0.56$ (6.3\sigmc) in the highest [Ba/Fe] bin compared to just $+0.30$ (5.0\sigmc) in the RGB subsample. Since we are controlling for distance, we emphasize that this gap is not likely to be caused by selection effects.

For the HOT subsample, we find evidence to support a difference in the binary population of Ba-rich vs. Ba-normal stars only in the highest [Ba/Fe] bin. At [Ba/Fe]~$=[1.5,3.0)$, the Ba-rich--doppelganger difference is significant at the 2.8\sigmc~level with a value of $+0.46$, implying an excess of binaries among the Ba-rich population. At lower [Ba/Fe], the difference is positive only sporadically and never exceeds 2\sigmc, in part due to large errorbars likely driven by small sample sizes. 

Figure \ref{fig:mc_ruwe} also reveals an unexpected trend. All three evolutionary state subsamples have negative Ba-rich--doppelganger differences for $0.1 \leq$~[Ba/Fe]~$< 0.6$, often with significances exceeding 3\sigmc. Although \deltaruwe~$> 0$ does not guarantee binarity, this may imply a larger population of RUWE-detectable binaries among the doppelganger stars, the opposite of what would be expected from the binary mass transfer scenario. The top row of Figure \ref{fig:mc_ruwe} shows that this behavior is driven almost entirely by the doppelganger population, where $f_{\mathrm{RUWE}}$ increases by $\approx$0.10 between [Ba/Fe]~$= 0.1$ and [Ba/Fe]~$= 0.5$ before turning over, decreasing, and eventually plateauing at [Ba/Fe]~$\approx 0.8$. By contrast, the Ba-rich population is flat in $f_{\mathrm{RUWE}}$ in the same low-to-intermediate [Ba/Fe] range.

The source of this trend is unclear. We note that the trend is present both with and without the distance correction, disfavoring a selection effect based on distance. However, RUWE is also sensitive to other parameters that we do not match on, such as apparent magnitude. We tested adding Gaia's \code{phot\_g\_mean\_mag} as a constraint along with the BSTEP distance and observed that the doppelganger baseline appears to flatten out slightly -- but the addition of two matching constraints also reduced our sample size severely, so we cannot confidently generalize this result to the entire population. Further investigation is beyond the scope of this work, though we do examine RV scatter as an independent, non-astrometric indicator of binarity, which we discuss in the next section.

\subsection{Radial velocity scatter} \label{sec:results:rvs}

The orbital motion of an unresolved binary produces periodic variations in the observed radial velocity (RV) of its primary. For a system with orbital period $P$, eccentricity $e$, component masses $M_1$ and $M_2$, and inclination $i$, the RV semi-amplitude of the primary is
\begin{equation}
    K_1 = \left(\frac{2\pi G}{P}\right)^{1/3} \frac{M_2 \sin i}{(M_1+M_2)^{2/3}} \frac{1}{\sqrt{1-e^2}},
    \label{eq:rv_semiamplitude}
\end{equation}
Two features of Equation \ref{eq:rv_semiamplitude} are relevant here. First, $K_1$ increases with companion mass ($M_2$) and decreases with orbital period, so RV variability is easiest to detect in close binaries with massive companions. This makes RVs complementary to RUWE, which from Equation \ref{eq:photocenter} is most sensitive to \textit{wide} binaries. Second, the $\sin i$ term means that a binary viewed face-on produces no RV signal at all, regardless of its architecture, while the same system could still produce detectable photocenter motion. RUWE and RVs therefore probe overlapping but distinct regions of binary parameter space, and agreement (or disagreement) between them is informative as to the architectures of the underlying binary population.

Fully determining the orbit of a binary from RVs alone requires many measurements sampling a substantial fraction of the orbital period. However, such campaigns are very observationally expensive. Most known systems have periods ranging from hundreds to thousands of days \citep{jorissen2019, escorza2019, escorza2023}, so characterizing even a single orbit requires years of monitoring. This approach is not available to us for our matched catalog, which contains over 100,000 Ba-rich stars. Instead we adopt a statistical approach, asking not whether any individual star is a binary but whether the Ba-rich population as a whole shows more RV variability than the Ba-normal doppelganger population.

We have two RV measurements available for the stars in our matched catalog. GALAH DR3 provides a single-epoch RV measured from the same spectrum used to derive the stellar parameters and abundances, taken at a time $t_{\mathrm{GALAH}}$. Gaia DR3 provides a combined RV derived from spectra collected over the first 34 months of the mission, though the method used to combine them depends on the apparent magnitude of the source \citep{katz2023}. For bright stars (\code{grvs\_mag} $\leq 12$), the reported RV is the median of the single-transit RVs, and the reported error is the uncertainty on that median subject to a floor of 0.113 km s$^{-1}$. For fainter stars, whose single-transit RVs are too noisy to be useful individually, the RV is measured from the mean of the cross-correlation functions for each transit. 

Following \citet{castrotapia2024}, we quantify the consistency of these two measurements using their difference normalized by their combined uncertainty:
\begin{equation}
    \Delta_{\mathrm{RV},i} = \frac{v_{\mathrm{GALAH},i} - v_{\mathrm{Gaia},i}}{\sqrt{\sigma_{\mathrm{GALAH},i}^2 + \sigma_{\mathrm{Gaia},i}^2}}.
    \label{eq:delta_rv}
\end{equation}
A star whose RV is genuinely constant should have $\Delta_{\mathrm{RV}}$ consistent with zero to within the measurement errors, while a star whose RV changed between $t_{\mathrm{GALAH}}$ and the Gaia baseline will have $|\Delta_{\mathrm{RV}}|$ significantly greater than zero. Normalizing by the errors is essential here because the two surveys have very different precisions: the average GALAH RV uncertainty for our sample is 0.12 km s$^{-1}$, while the average Gaia RV uncertainty is 1.79 km s$^{-1}$. An unnormalized difference would preferentially flag stars with poorly-measured Gaia RVs rather than stars that are actually variable.

Two key limitations follow from basing our \rvs~metric on just two RV epochs. First, we do not know the orbital phase at which either measurement was taken, so a binary observed near the same phase in both surveys will be missed regardless of its amplitude. Second, the Gaia RVs are averaged over a 34-month baseline, which will suppress the apparent variability of binaries with periods shorter than that baseline. Each of these effects reduces our sensitivity to real binaries, but none of them preferentially affects the Ba-rich or doppelganger sample. We therefore expect $\Delta_{\mathrm{RV}}$ to underestimate the true binary fraction of both populations while leaving the difference between them largely unbiased.

\begin{figure*}
    \centering
    \includegraphics[width=\linewidth]{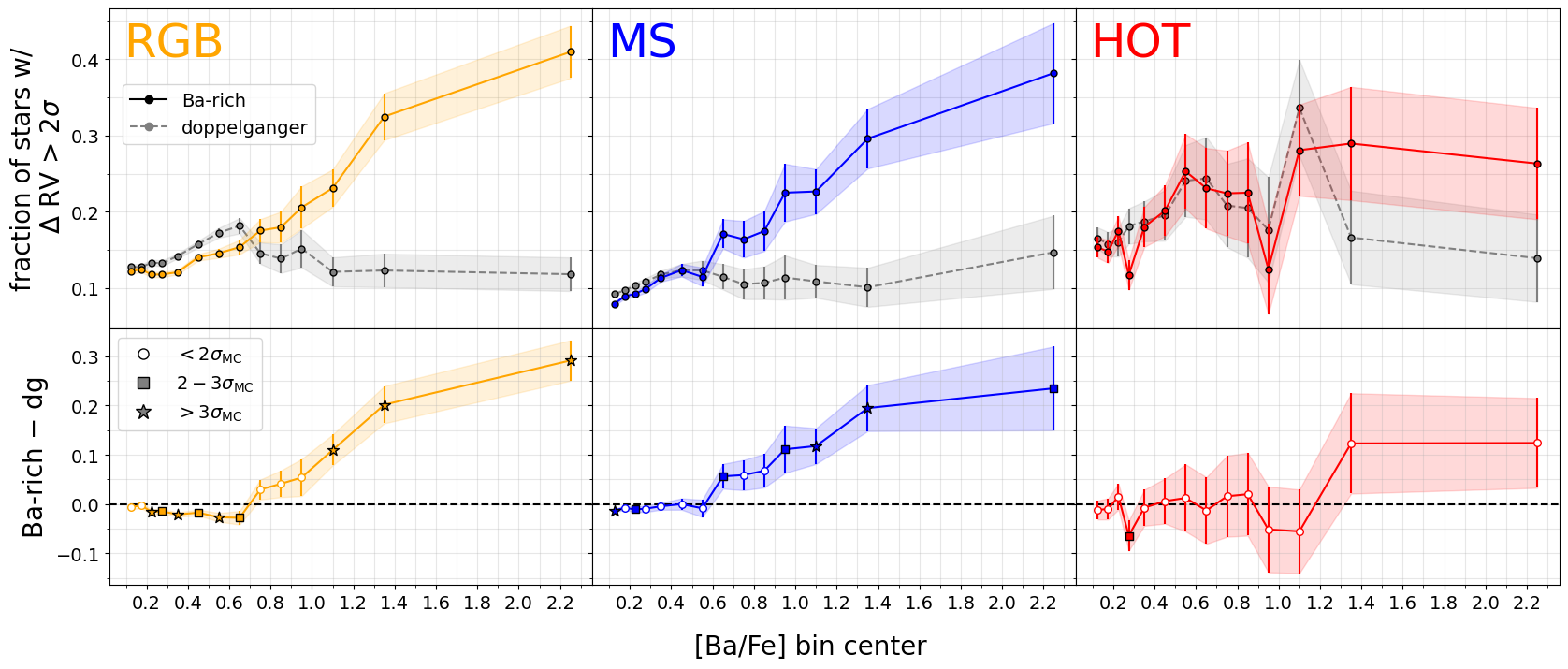}
    \caption{Results from our Monte Carlo analysis of the normalized radial velocity difference \rvs~(see Equation \ref{eq:delta_rv}), using the fraction of stars with \rvs~$>2$ as our summary statistic. See Figure \ref{fig:mc_ruwe} for a general explanation of the different curves and symbols. We find evidence for an excess Ba-rich stars with \rvs~$>2$ (potential binaries) at intermediate-to-high [Ba/Fe] for the RGB and MS subsamples. In contrast, the HOT subsample shows no significant difference between Ba-rich and Ba-normal stars across the [Ba/Fe] range, though the positive trend in the two highest bins is suggestive.}
    \label{fig:mc_rvs}
\end{figure*}

We use our Monte Carlo procedure to compare the \rvs~distributions of the Ba-rich and matched doppelganger samples, adopting the fraction of stars with $|$\rvs$|> 2$ (hereafter $f_{\mathrm{RV}}$) as our summary statistic. This threshold requires the two RVs to be separated by at least twice their combined standard error, i.e. a $2\sigma$ criterion on the difference. We include in our analysis all 104,060 matched Ba-rich stars with a valid \rvs~measurement, excluding just 1625 stars ($< 2$\%) due to missing GALAH or Gaia RVs. Figure \ref{fig:mc_rvs} shows the results of this analysis. Positive and negative values for the Ba-rich--doppelganger difference indicate that the Ba-rich stars typically have a higher or lower $f_{\mathrm{RV}}$ than their doppelgangers, respectively. 

The RGB and MS Ba-rich stars show clear evidence of higher $f_{\mathrm{RV}}$, potentially corresponding to a higher binary fraction, at high [Ba/Fe]. In both subsamples, the Ba-rich--doppelganger difference is small ($< 0.05$) and mildly negative for $0.1 \leq$~[Ba/Fe]~$< 0.6$ before transitioning to positive values at [Ba/Fe]~$=[0.6, 0.7)$ for MS stars and $[0.7, 0.8)$ for RGB stars. Both differences remain positive and increase in magnitude as [Ba/Fe] increases. The MS difference reaches 3.2--4.2\sigmc~significance for $1.0 \leq$~[Ba/Fe]~$< 1.5$ and 2.8\sigmc~at [Ba/Fe]~$=[1.5, 3.0)$, while the RGB difference reaches 3.5--7.1\sigmc~significance for $1.0 \leq$~[Ba/Fe]~$< 3.0$. We note that this is the same range in which the RUWE signal (Section \ref{sec:results:ruwe}) exceeds 3\sigmc~significance.

The HOT Ba-rich stars show little evidence to support a difference in the $f_{\mathrm{RV}}$ of Ba-rich vs. Ba-normal stars. The Ba-rich--doppelganger difference exceeds 2\sigmc~significance in just one low-[Ba/Fe] bin, where the signal is opposite in sign to what would be expected under the binary mass transfer scenario. In most other bins, the signal is consistent with 0, indicating no difference between the populations. The most interesting deviation from this trend occurs in the two highest [Ba/Fe] bins, $1.2 \leq$~[Ba/Fe]~$<3.0$, where the Ba-rich--doppelganger difference is positive with a value of $> 0.10$. Aggregating the two bins gives a difference of $+0.12$ at 1.8\sigmc~significance. Although this result still falls short of 2\sigmc, it is suggestive of a low-amplitude signal that might become significant with larger sample sizes.

\subsection{Stellar rotation rate} \label{sec:results:vbroad}

Enrichment in heavy elements from either internal processes or external accretion may be linked to differences in stellar rotation rate. Am/Fm stars, whose strong metal lines are typically attributed to radiative levitation, have been found to rotate more slowly than chemically normal A and F stars \citep{xiang2020}. Separately, theoretical models show that mass transfer from a binary companion often spins up the accretor star, increasing its rotation rate \citep{packet1981, jeffries1996, theuns1996, matrozis2017}. We therefore search for signatures of slower or faster rotation among our Ba-rich stars as part of our investigation of enrichment mechanisms.

GALAH DR3 provides a line-broadening measurement \vbroad~for all 105,685 Ba-rich stars in our matched catalog. \vbroad~includes both stellar rotation ($v\sin{i}$) and macroturbulence ($v_{\mathrm{mac}}$). These effects are degenerate at the resolution of GALAH \citep{buder2021}, meaning that macroturbulence effectively sets a lower limit on \vbroad, reducing its sensitivity to rotation differences for stars near this limit. Estimating the limit as the 5th percentile of \vbroad~across the entire high-quality catalog (including both Ba-rich and doppelganger stars) yields 5.15, 4.65, and 8.98 km/s for RGB, MS, and HOT stars, respectively, consistent with expected macroturbulent velocities for cool giants, solar-type dwarfs, and F stars \citep{gray1984, gray2005, hekker2007}. These limits are small compared to the mean \vbroad~of each subsample --- $\bar{v}_{\mathrm{broad}} = 6.92$, $8.19$, and $24.57$ km/s for RGB, MS, and HOT Ba-rich stars --- so we do not expect macroturbulence to have a significant effect on our results.

In principle, \vbroad~may also include other sources of line broadening, such as the presence of an unresolved binary companion. However, this effect should be negligible for white dwarf companions due to their low luminosities, and comparable between our two samples for other types of companions given our matching procedure. We therefore expect that differences in \vbroad~between our samples will primarily reflect differences in stellar rotation.

We use our Monte Carlo procedure to compare the \vbroad~distributions of the Ba-rich and matched Ba-normal samples using two summary statistics. The first is the mean \vbroad. The second is the fast rotator fraction $f_{\mathrm{rot}}$, defined as the fraction of stars with \vbroad~$> 1.5\bar{v}_{\mathrm{broad}}$. We define this threshold relative to $\bar{v}_{\mathrm{broad}}$ because the \vbroad~distributions of our subsamples span very different regimes, and there is no singular value that would select fast rotators in every subsample simultaneously. The resulting thresholds are 10.37, 12.29, and 36.86 km/s for RGB, MS, and HOT stars, but note that our results are largely unchanged for thresholds of 10--20 km/s (RGB), 8--30 km/s (MS), and 25--40 km/s (HOT). 

We investigate two different metrics because we expect the behavior of \vbroad~to vary depending on the underlying Ba enrichment mechanism. Stars experiencing radiative levitation should exhibit slower rotation as a population (a bulk shift), while spin-up from mass transfer is a short-lived signal that may only be present in a small fraction of binaries (an outlier population). In practice, we find that the two statistics show very similar behavior in most regimes, so we choose to focus on the $f_{\mathrm{rot}}$ results. The mean results are described in text below where relevant.

\begin{figure*}
    \centering
    \includegraphics[width=\linewidth]{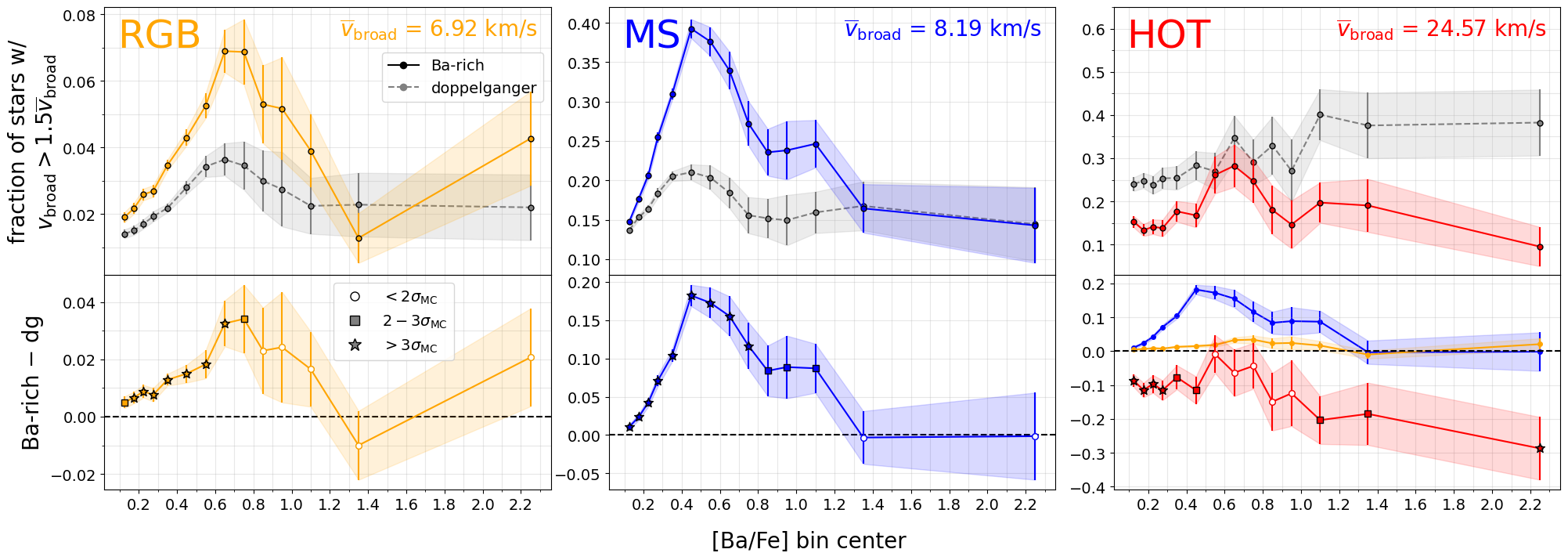}
    \caption{Results from our Monte Carlo analysis of \vbroad, using the fraction of stars with \vbroad~$> 1.5\bar{v}_{\mathrm{broad}}$ as our summary statistic. Here, $\bar{v}_{\mathrm{broad}}$ is the mean \vbroad~of all Ba-rich stars in each subsample, with values of 6.92, 8.19, and 24.57 km/s for RGB, MS, and HOT stars, respectively. See Figure \ref{fig:mc_ruwe} for a general explanation of the different curves and symbols. Each column has different y-axis scales to account for differences in range. To facilitate comparison, the RGB and MS curves have been added to the bottom panel of column 3. We find evidence for an excess of fast rotators among RGB and MS Ba-rich stars with intermediate [Ba/Fe], and for a deficit of fast rotators among HOT Ba-rich stars with intermediate-to-high [Ba/Fe].}  
    \label{fig:mc_vbroad}
\end{figure*}

Figure \ref{fig:mc_vbroad} shows the results of the $f_{\mathrm{rot}}$ analysis. Positive and negative values for the Ba-rich--doppelganger difference indicate that the Ba-rich stars typically have a higher or lower fraction of fast rotators than their doppelgangers, respectively. The three evolutionary states occupy distinct ranges of \vbroad~values, in alignment with stellar evolution theory: HOT stars, which fall above the Kraft break, rotate fastest, while the oldest/most evolved (RGB) stars rotate slowest.

In the RGB subsample, we find a small but significant excess of fast rotators among Ba-rich stars with [Ba/Fe]~$< 0.8$. The Ba-rich--doppelganger $f_{\mathrm{rot}}$ difference is positive and significant at the 2.5--6.3\sigmc~level for every bin in this range, increasing from $+0.005$ at [Ba/Fe]~$= [0.1,0.15)$ to $+0.034$ at $[0.7,0.8)$. It remains positive at low significance (1.2--1.5\sigmc) for all bins where [Ba/Fe]~$\geq0.8$, except [Ba/Fe]~$= [1.2,1.5)$, where it is negative and consistent with zero (0.8\sigmc). The mean \vbroad~shows no corresponding signal: the Ba-rich--doppelganger difference never exceeds 3\sigmc, and exceeds 2\sigmc~sporadically in just 4 bins. Across the entire [Ba/Fe] range, the average mean \vbroad~difference is 0.025 km/s and the maximum difference is 0.36 km/s, both of which fail to exceed the reported precision of GALAH DR3 \vbroad~measurements \citep[0.83 km/s;][]{buder2021}. The RGB signal therefore reflects a small population of fast rotators rather than a shift of the distribution as a whole.

In the MS subsample, we find a much larger excess of fast rotators among Ba-rich stars with low-to-intermediate [Ba/Fe]. For $0.10 \leq$~[Ba/Fe]~$< 0.8$, the Ba-rich--doppelganger $f_{\mathrm{rot}}$ difference is significant at the 3.2--13.1\sigmc~level in every bin. It rises from $+0.011$ at [Ba/Fe]~$= [0.10,0.15)$ (3.3\sigmc) to a peak of $+0.172$ at [Ba/Fe]~$= [0.5,0.6)$ (8.7\sigmc), then declines in both magnitude and significance toward higher [Ba/Fe]. The difference is positive but below 3\sigmc~significance for $0.8 \leq$~[Ba/Fe]~$< 1.2$, and consistent with 0 above that. We find similar behavior for mean \vbroad, where the Ba-rich--doppelganger difference is significant at the 3.3--14.7\sigmc~level for [Ba/Fe]~$< 0.8$, with an average value of 1.90 km/s and a range of 0.16 to 3.62 km/s. The mean \vbroad~difference peaks in the same bin as the $f_{\mathrm{rot}}$ difference ([Ba/Fe]~$=[0.5, 0.6)$) before declining in magnitude and significance towards higher [Ba/Fe]. Faster rotation among MS Ba-rich stars therefore reflects a shift of the distribution as a whole, rather than an outlier population.

In the HOT subsample, we find a deficit of fast rotators (i.e. slower rotation) among Ba-rich stars that strengthens with [Ba/Fe]. The $f_{\mathrm{rot}}$ difference is negative in every [Ba/Fe] bin. A decreasing trend emerges at intermediate-to-high [Ba/Fe], with the difference growing from $\approx$ $-0.069$ at $0.6 \leq$~[Ba/Fe]~$< 0.9$ to $-0.287$ in the highest bin. The bins with [Ba/Fe]~$\geq 1.0$ are significant at the 2.0--3.1\sigmc~level, while those with $0.6 \leq$~[Ba/Fe]~$< 1.0$ are consistent with 0 or marginal (0.6--1.8\sigmc). For mean \vbroad, we find a similar decrease at high [Ba/Fe], but no consistent signal at low [Ba/Fe]. The mean \vbroad~difference decreases steadily from $-2.2$ km/s at [Ba/Fe]~$= [0.6,0.7)$ to $-9.0$ in the highest bin, and is significant at the 2.1--3.2\sigmc~level for all bins with [Ba/Fe]~$\geq 1.0$. For [Ba/Fe]~$< 0.6$, the difference is negative in all but one bin, but exceeds 2\sigmc~only for $0.15 \leq$~[Ba/Fe]~$< 0.25$. Slower rotation among HOT Ba-rich stars therefore reflects a shift of the distribution as a whole, and that shift becomes more pronounced toward high [Ba/Fe].

\subsection{Abundances} \label{sec:results:elements}

We have intentionally constructed our Ba-rich and doppelganger samples to have contrasting [Ba/Fe] distributions and nearly identical [Mg/Fe] and [Fe/H] distributions (see Section \ref{sec:methods:construction} and Figure \ref{fig:bs_dg_param_match}). We now take advantage of the wealth of chemical information provided in GALAH DR3 to search for systematic differences in the abundances of other elements. As will be described below, different mechanisms of Ba enrichment are expected to leave distinct chemical fingerprints. 

For each star, GALAH DR3 provides abundance measurements for $\alpha$ and 31 unique elements: Li, C, O, Na, Mg, Al, Si, K, Ca, Sc, Ti, V, Cr, Mn, Fe, Co, Ni, Cu, Zn, Rb, Sr, Y, Zr, Mo, Ru, Ba, La, Ce, Nd, Sm, and Eu. These elements are usually divided into the following chemical families \citep{buder2019, kobayashi2020}:

\begin{enumerate}
    \item \textbf{lithium (Li):} Produced during Big Bang nucleosynthesis and in classical novae. 
    \item \textbf{CNO elements (C, O):} Produced during hydrostatic nuclear fusion in massive stars and released into the ISM by core-collapse supernovae (SNe II). C is also produced in low-mass stars, SNe II, and AGB stars, though the relative yields of these different channels remain uncertain. 
    \item \textbf{$\alpha$-elements (Mg, Si, Ca, Ti):} Produced in massive stars by $\alpha$-particle capture, and released into the ISM by SNe II. In GALAH DR3, these abundances are reported both individually and as a global [$\alpha$/Fe] value, which represents the error-weighted average of selected Mg, Si, Ca, and Ti lines \citep{buder2021}.
    \item \textbf{odd-Z elements (Na, Al, K):} Produced during SNe II and from C, O, and Ne fusion.
    \item \textbf{iron-peak elements (Sc, V, Cr, Mn, Fe, Co, Ni, Cu, Zn):} Produced during supernovae (primarily SNe II at earlier times, and thermonuclear supernovae (SNe Ia) more recently).
    \item \textbf{neutron-capture elements (Rb, Sr, Y, Zr, Mo, Ru, Ba, La, Ce, Nd, Sm, Eu):} Produced by neutron capture onto iron-peak seed nuclei, followed by $\beta$ decay. The \sproc~(\textit{slow}, low neutron flux) is expected to occur in thermally-pulsating AGB stars and the winds of massive stars, while the \rproc~(\textit{rapid}, high neutron flux) requires more extreme conditions (e.g. SNe II, double neutron star mergers). Although most of these elements receive contributions from both channels, they are conventionally labeled by the channel that dominates their production in solar system material: Sr, Y, Zr, Ba, La, and Ce as \sproc~elements; Rb, Ru, Sm, and Eu as \rproc~elements; and Mo and Nd as mixed \citep{bisterzo2014, hansen2014}.   
\end{enumerate}

In the binary mass transfer scenario, Ba is produced in the AGB companion along with C and other neutron-capture elements. Third dredge-up during the thermally-pulsating AGB (TP-AGB) phase brings the newly synthesized elements to the stellar surface, where they can be transferred to the other star. Because the composition of the transferred material depends on the initial mass and metallicity of the AGB polluter, we use yield tables from the AGB nucleosynthesis models of \citet{karakas2016, karakas2018} as a reference point for the trends we might expect to see in GALAH. At the metallicities of our sample ($Z =$ 0.0028--0.03), the models that experience third dredge-up produce significant amounts of every neutron-capture element GALAH DR3 measures, including those usually classified above as \rproc~elements. The resulting enhancements are typically largest for Sr, Y, Zr, Ba, La, Ce, and Nd (e.g. $\approx$1--2 dex at $Z = 0.007$); slightly smaller for Ru, Mo, and Sm; and much smaller for Eu and Rb. C is enhanced significantly (e.g. $\approx$0.5--1 dex at $Z = 0.007$) in all but the most massive models. The models also predict enhancements of $\approx$0.1--0.5 dex in Na, Co, and Cu; $\lesssim$ 0.1--0.2 dex in Mg, Al, Sc, Ni, and Zn; and essentially no enhancement ($< 0.1$ dex) in the remaining $\alpha$ and iron-peak elements (O, Si, K, Ca, Ti, V, Cr, and Mn). Observed barium stars broadly follow these patterns, showing enhanced \sproc~abundances while retaining $\alpha$- and iron-peak abundances similar to normal stars of the same metallicity \citep{decastro2016,cseh2022}.

Conversely, radiative levitation is expected to produce element-specific abundance anomalies that do not necessarily follow nucleosynthetic families. The radiative force experienced by a given element depends on its atomic transitions and the local stellar radiation field, meaning that even neighboring elements on the periodic table can be levitated to very different degrees. The textbook example of this phenomenon is the Am/Fm stars, which have radiative outer envelopes and effective temperatures of $\approx$7000--10,000 K \citep{gebran2010,niemczura2015,xiang2020,zhang2023}. In these stars, surface Fe is enhanced by $\approx$0.3--0.5 dex \citep{fossati2007,fossati2008,gebran2010,catanzaro2019,mashonkina2024}. This enhancement biases the [X/Fe] abundances of other elements. The other iron-peak elements are enhanced in similar amounts to Fe, so their [X/Fe] anomalies are typically $\lesssim$ 0.3 dex and do not have a consistent sign between studies. The clearest Am/Fm signatures in [X/Fe] are instead strong depletions in Ca ($-0.3$ to $-1.1$ dex) and Sc ($-0.8$ to $-1.4$ dex); milder depletions of C ($\approx -0.6$ dex) and O ($-0.4$ to $-0.9$ dex); and enhancements of the neutron-capture elements, ranging from $\approx$0.2--0.7 dex for Sr and Zr to $\approx$0.5--1.2 dex for Y, Ba, La, Ce, Nd, Sm, and Eu \citep{fossati2007,fossati2008,gebran2010,catanzaro2019,casamiquela2022,mashonkina2024}. Hot, Ba-rich stars consistent with this pattern have already been identified in GALAH DR3 (Section 6.5.2 of \citealt{buder2021}; see also \citealt{levine2026}).However, our standard method of doppelganger selection requires similarity in both [Fe/H] and [Mg/Fe] and will therefore suppress the expected radiative levitation signatures. This effect is discussed in more detail in Sections \ref{sec:results:elements:caveats} and \ref{sec:discussion:hot}.

Each abundance measurement in GALAH DR3 is accompanied by an uncertainty and a quality flag. For our Monte Carlo analysis of each element X, we consider only stars with \code{flag\_X\_fe == 0}, indicating no problems with the abundance determination. This reduces the size of the matched catalog by $< 5$\% for Ca, Cr, K, Mn, Na, Sc, Si, and Y; $\approx$5--20\% for Al, Cu, Ni, O, Ti, and Zn; $\approx$40--60\% for Ce, Co, Eu, La, Nd, Sm, V, and Zr; 70\% for C and Li; and $\geq$90\% for Mo, Rb, Ru, and Sr. For certain elements and evolutionary states, the remaining stars do not populate all of our [Ba/Fe] bins. We nonetheless use our Monte Carlo procedure to compare the [X/Fe] distributions of the Ba-rich and matched doppelganger samples for all 32 elements, adopting the mean as our summary statistic. To ensure robust statistics, bins with fewer than 3 matched Ba-rich stars are excluded from our analysis.

\begin{figure*}
    \centering
    \includegraphics[width=\linewidth]{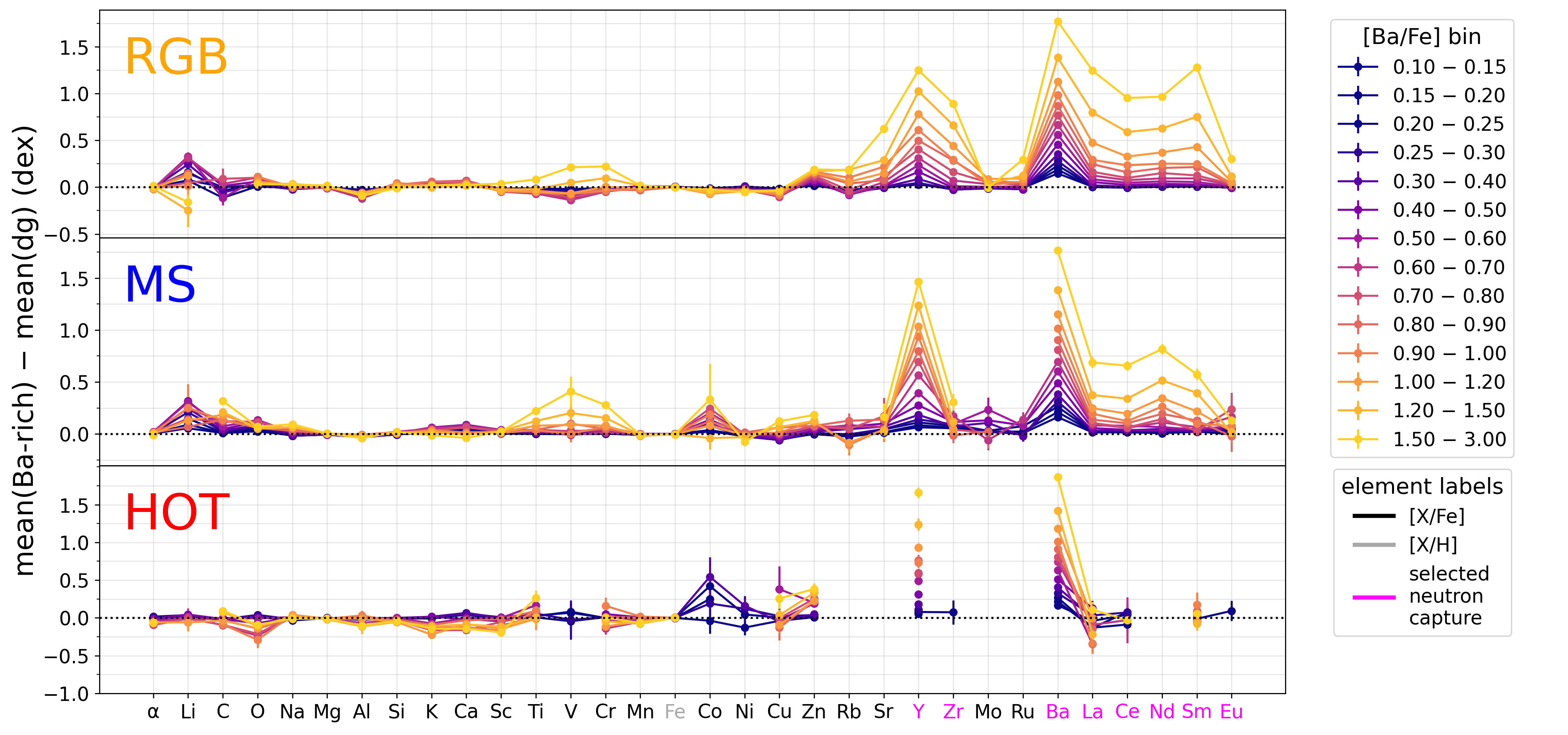}
    \caption{Results from our Monte Carlo analysis of the 32 unique abundances provided in GALAH DR3, sorted by atomic number (except for the aggregate measurement [$\alpha$/Fe], which is placed at the front) and divided by evolutionary state. Each colored curve shows the Ba-rich--doppelganger difference of means for a given [Ba/Fe] bin, with darker colors corresponding to low [Ba/Fe] and lighter colors corresponding to high [Ba/Fe]. Abundances are [X/Fe] values, except for Fe, which is provided as [Fe/H]. The 8 neutron-capture elements that we focus on (see also Figure \ref{fig:elements_detail}) are highlighted in pink. Missing points correspond to bins and elements in which fewer than 3 matched Ba-rich--Ba-normal pairs had valid abundance measurements.}
    \label{fig:elements}
\end{figure*}

\begin{figure*}
    \centering
    \includegraphics[width=\linewidth]{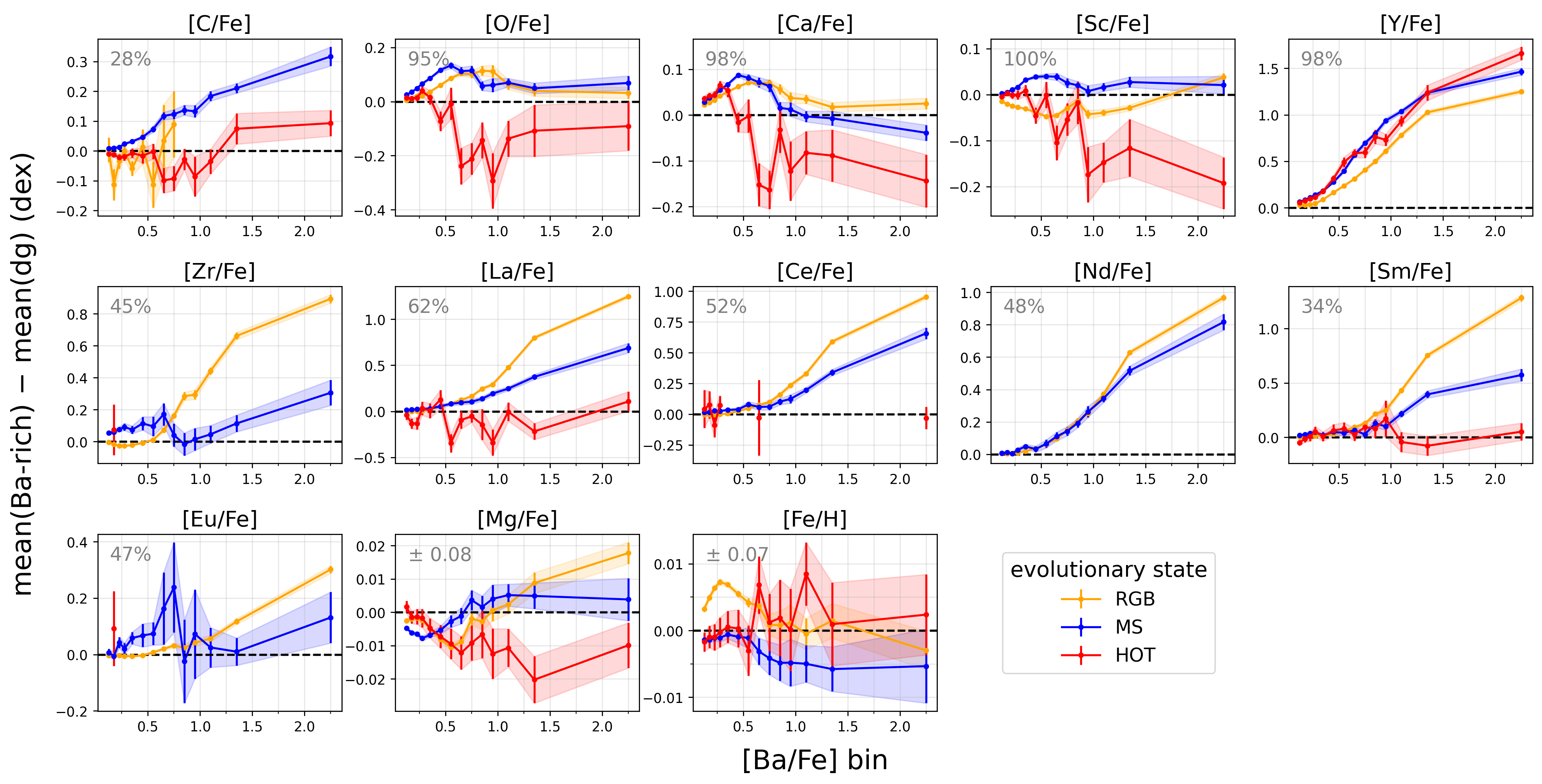}
    \caption{Detailed results from our Monte Carlo abundance analysis for the 13 elements that are (1) well-represented in our sample; (2) expected to be strongly affected by either AGB mass transfer (AMT) or radiative levitation (RL); and (3) have predictions that are consistent in sign across the RL literature. The neutron-capture elements (Y, Zr, La, Ce, Nd, Sm, and Eu) are enhanced by both AMT and RL; C is depleted by RL and enhanced by AMT; Mg, O, Ca, and Sc are depleted by RL, but unaffected by AMT; and Fe is enhanced by RL, but unaffected by AMT. Each panel shows the Ba-rich--doppelganger difference of means (lines) and corresponding uncertainties (errorbars and shaded regions) as a function of [Ba/Fe] for the three evolutionary state subsamples: RGB in orange, MS in blue, and HOT in red. Grey numbers in the upper-left hand corner of each panel report the fraction of our matched Ba-rich stars with valid measurements for that element, except Mg and Fe. For these two elements, the fractions are 100\% by construction, so we instead report our imposed matching tolerances (dex).}
    \label{fig:elements_detail}
\end{figure*}

Figure \ref{fig:elements} shows the Ba-rich--doppelganger differences for the 32 elements as a function of atomic number. Positive and negative values for the Ba-rich--doppelganger difference indicate that the mean [X/Fe] of Ba-rich stars is higher or lower than that of their doppelgangers, respectively. Given the large number of elements, we focus our discussion on a subset that satisfies three criteria. First, the element must be well represented in our sample, with valid measurements for at least $\approx$30\% of matched pairs. Second, at least one of the two enrichment mechanisms must predict a substantial ($\gtrsim$ 0.3 dex) difference in [X/Fe]. Third, the sign of the predicted radiative levitation anomaly must be consistent across the Am/Fm literature. Eleven elements meet these criteria -- C, O, Ca, Sc, Y, Zr, La, Ce, Nd, Sm, and Eu -- and Figure \ref{fig:elements_detail} shows the differences for these elements as a function of [Ba/Fe]. Results for the other elements are presented and discussed briefly in Appendix \ref{appendix:elements}.

We note that elements with weak spectral lines are susceptible to detection biases. A weak line will yield a reported abundance only when it is strong enough to measure, either because the star is genuinely enhanced or because noise or blending has strengthened it. Among chemically normal stars, the reported abundances of weak-lined elements will therefore be biased high. We assess this effect using the mean abundances of our Ba-normal doppelgangers. In the RGB subsample, where lower \Teff~and \logg~usually lead to stronger lines, the mean [X/Fe] of the doppelgangers is $\lesssim$ 0.3 dex for every well-measured neutron-capture element. In the MS and HOT subsamples, however, several of these elements are strongly affected. Across our [Ba/Fe] bins, the mean [X/Fe] of MS doppelgangers ranges from $\approx$0.4--0.9 dex for La, Nd, Sm, and Eu, and reaches 1.5 dex for Zr. For HOT doppelgangers, the corresponding values are $\approx$0.7--1.3 dex for La, Sm, and Eu, and $\approx$1.9 dex for Zr. Ce is less affected, with mean [Ce/Fe] of $\approx$0.1--0.4 dex for MS doppelgangers and $\approx$0.2--0.9 dex for HOT doppelgangers. In contrast, Ba, Y, C, O, Ca, and Sc show no comparable offsets in any subsample. 

Ba-rich stars will be less susceptible to detection biases, since genuine enhancement strengthens their lines. For example, we find that the fraction of MS Ba-rich stars with reported La abundances rises from $\approx$25\% at [Ba/Fe]~$< 0.5$ to $\approx$80--90\% at [Ba/Fe]~$\geq 0.9$. Detection biases therefore inflate the doppelganger baseline more than the Ba-rich mean, and our reported Ba-rich--doppelganger differences likely underestimate the true enhancement of affected elements in the MS and HOT subsamples, especially at high [Ba/Fe]. The results presented below should be interpreted with this caveat in mind.

\subsubsection{Neutron-capture elements} \label{sec:results:elements:neutron}

By construction, the Ba-rich--doppelganger difference for [Ba/Fe] itself is positive and monotonically increasing for all subsamples, rising from $\approx$0.15 dex in the lowest [Ba/Fe] bin to $\approx$1.8 dex in the highest. After Ba, the best-measured \sproc~element in our sample is Y, for which we retain 103,101 out of 105,685 matched pairs (97.5\%) after quality cuts. We find that Y tracks Ba closely and is the only neutron-capture element besides Ba to show a significant enhancement across all evolutionary states. The Ba-rich--doppelganger Y difference is significant at the 3\sigmc+ level for all bins and subsamples, reaching 1.25 dex (55\sigmc) for RGB stars, 1.46 dex (40\sigmc) for MS stars, and 1.66 dex (24\sigmc) for HOT stars in the highest [Ba/Fe] bin. 

The RGB and MS subsamples also show coherent enhancement in the other well-measured neutron-capture elements, with the strongest enhancement occurring in the highest [Ba/Fe] bin. For RGB stars, the Ba-rich--doppelganger difference at [Ba/Fe]~$= [1.5,3.0)$ is 0.89 dex (34\sigmc) for Zr, 1.25 dex (61\sigmc) for La, 0.97 dex (53\sigmc) for Nd, 0.95 dex (50\sigmc) for Ce, and 1.28 dex (43\sigmc) for Sm. La, Ce, Nd, and Sm are enhanced at the 3\sigmc+ level in every RGB bin above [Ba/Fe]~$\approx 0.3$, while Zr achieves the same significance only for [Ba/Fe]~$\geq 0.6$. We find similar but consistently weaker trends in the MS subsample, with corresponding differences of 0.31 dex (3.9\sigmc) for Zr, 0.69 dex (13\sigmc) for La, 0.66 dex (14\sigmc) for Ce, 0.82 dex (16\sigmc) for Nd, and 0.57 dex (10\sigmc) for Sm. However, the MS doppelgangers are affected by the detection bias described above, so these differences likely underestimate the true enhancement.

Eu, the least enhanced neutron-capture element in the theoretical AGB yield tables, is also the least enhanced neutron-capture element in our sample. The RGB Eu difference is within 0.01 dex of 0 below [Ba/Fe]~$= 0.5$, becomes positive with 3\sigmc+ significance at [Ba/Fe]~$= [0.6,0.7)$, and climbs to 0.30 dex (23\sigmc) in the highest bin. The MS Eu signal is much weaker. Although the difference appears to turn upwards in the highest [Ba/Fe] bin, reaching a value of 0.13 dex, it does not achieve 3\sigmc~significance in any bin. Though Eu is affected by detection bias in the MS subsample, this result may also be driven by small sample sizes; the RGB subsample has an average of $\approx$3500 stars per bin, but the MS sample has just 60.

The availability of reliable neutron-capture abundances beyond Ba and Y is much more limited for the HOT subsample, with only La and Sm available across the entire [Ba/Fe] range. In these elements, the HOT stars behave very differently than the RGB and MS stars. The HOT Sm difference is consistent with zero over the full [Ba/Fe] range, and the HOT La difference is mildly negative, reaching $-0.35$ dex (3.5\sigmc) at [Ba/Fe]~$= [0.5,0.6)$ and remaining below 2.5\sigmc~significance elsewhere. However, the HOT doppelgangers with valid La and Sm measurements have mean [La/Fe]~$\approx$ 1.1--1.3 dex and [Sm/Fe]~$\approx$ 0.7--0.8 dex, so these comparisons are dominated by detection bias. We therefore cannot determine conclusively whether HOT Ba-rich stars are enhanced (or not) in the heavier neutron-capture elements.

\subsubsection{Carbon and oxygen} \label{sec:results:elements:co}

C and O provide one of the cleanest contrasts between the two enrichment mechanisms considered here. While theoretical AGB yields predict strong C enhancement and essentially no change in O, Am/Fm stars are usually depleted in both elements.

We find clear evidence for C enhancement among MS Ba-rich stars. The MS C difference exceeds 5\sigmc~in every bin, rising steadily from 0.01 dex in the lowest bin to 0.32 dex (10\sigmc) in the highest. For RGB stars, the C difference is undefined at high [Ba/Fe], and the nine bins below [Ba/Fe]~$= 0.8$ show differences consistent with zero to within 2.4\sigmc, with uncertainties roughly an order of magnitude larger than those of the MS subsample. We emphasize that this is a data limitation rather than a strictly physical result, as very few Ba-rich RGB stars have valid C abundances ($\leq$ 25 per bin). However, physics may also drive a weaker C signature in RGB stars, since surface C is converted to N during first dredge-up \citep{iben1965, gratton2000}. For HOT stars, the C difference does not reach 3\sigmc~in any bin. It is mildly negative at intermediate [Ba/Fe] and positive in the two highest bins ($+0.07$ dex at 1.4\sigmc~and $+0.09$ dex at 2.1\sigmc).

In both the RGB and MS subsamples, O is mildly enhanced at intermediate [Ba/Fe] and declines at high [Ba/Fe]. The RGB difference reaches a plateau of $\approx$0.10--0.11 dex (5--12\sigmc) for $0.6 \leq$~[Ba/Fe]~$< 1.0$ before declining to 0.03 dex (1.5\sigmc) in the highest bin. The MS difference peaks at 0.13 dex (12\sigmc) at [Ba/Fe]~$= [0.5,0.6)$ before declining to $\approx$0.05--0.07 dex (2.5--4.5\sigmc) above [Ba/Fe]~$= 0.8$. In contrast, HOT Ba-rich stars are depleted in O at intermediate-to-high [Ba/Fe], reaching $-0.24$ dex (3.5\sigmc) at [Ba/Fe]~$= [0.6,0.7)$ and $-0.21$ dex (3.6\sigmc) at [Ba/Fe]~$= [0.7,0.8)$. The signal then weakens in both magnitude and significance in the highest [Ba/Fe] bins, with a value of just $-0.09$ dex (1\sigmc) at [Ba/Fe]~$= [1.5,3.0)$.

\subsubsection{Calcium and scandium} \label{sec:results:elements:casc}

 Ca and Sc are the defining signatures of the Am/Fm phenomenon and essentially unaffected by AGB mass transfer. In the RGB and MS subsamples, both elements show only small differences between Ba-rich and Ba-normal stars. For Ca, we find mild enhancement at low-to-intermediate [Ba/Fe], peaking at 0.07 dex (24\sigmc) for RGB stars and 0.09 dex (21\sigmc) for MS stars before weakening significantly to $\lesssim$ 0.06 dex for [Ba/Fe]~$\geq0.8$. For Sc, the RGB subsample shows mild depletion across most of the [Ba/Fe] range, peaking at $-0.05$ dex (25\sigmc) at [Ba/Fe]~$= [0.5,0.6)$. The MS subsample shows nearly opposite behavior, with positive Sc differences across the entire [Ba/Fe] range. The enhancement signature is strongest at low-to-intermediate [Ba/Fe], peaking at $+0.04$ dex (16\sigmc) at [Ba/Fe]~$= [0.3,0.4)$ before declining to become consistent with zero for [Ba/Fe]~$\geq 0.7$.

In contrast, the HOT subsample shows noisy, but stronger depletions in both elements at intermediate-to-high [Ba/Fe]. The HOT Ca difference is mildly positive at [Ba/Fe]~$< 0.3$ (0.04--0.07 dex), mirroring the RGB and MS behavior, but becomes negative for [Ba/Fe]~$> 0.5$, reaching $-0.15$ to $-0.16$ dex (3.3--3.9\sigmc) at [Ba/Fe]~$= [0.6,0.8)$ and $-0.14$ dex (2.5\sigmc) in the highest bin. The Sc difference is also negative for [Ba/Fe]~$> 0.4$, reaching $-0.15$ dex (3.4\sigmc) at [Ba/Fe]~$= [1.0,1.2)$ and $-0.19$ dex (3.4\sigmc) in the highest bin. These depletions have the correct sign for radiative levitation, but are several times smaller in magnitude than the literature values for Am/Fm stars. We discuss how our matching procedure may have created this difference in Section \ref{sec:results:elements:caveats}.

\subsubsection{Effects of our matching procedure} \label{sec:results:elements:caveats}

Our analysis likely underestimates the effects of radiative levitation, since our matching procedure controls for two of the elements that should be most affected: [Fe/H] and [Mg/Fe]. A levitated Ba-rich star appears more metal-rich and more $\alpha$-poor than its true composition, so matching on its \textit{observed} [Fe/H] and [Mg/Fe] will select doppelgangers that are genuinely metal-rich and $\alpha$-poor. The Fe and Mg levitation signatures are therefore removed by construction, and signatures in other elements may be weakened. In chemically normal stars, elements that track Mg in Galactic chemical evolution, such as O and Ca, decrease in [X/Fe] along with [Mg/Fe]. The $\alpha$-poor doppelgangers of a levitated star are therefore also poorer in these elements, which will cancel part of their levitation depletion. However, the amount of depletion that matching cancels cannot be much larger than the levitated star's own Mg depletion. In Am/Fm stars, O is typically depleted by a similar amount to Mg, Ca somewhat more strongly, and Sc much more strongly. Matching could therefore explain the weakness of our HOT O and Ca signals, but is probably not sufficient to explain the weakness of our HOT Sc signal.

To investigate this effect further, we examine the [Mg/Fe] and [Fe/H] results to look for trends within our matching tolerances, which are 0.07 dex for [Fe/H] and 0.08 dex for [Mg/Fe]. For HOT stars, the Ba-rich--doppelganger Mg difference is negative for all bins where [Ba/Fe]~$> 0.15$, indicating that the Ba-rich stars are slightly Mg-depleted relative to their doppelgangers. The signal is strongest at intermediate-to-high [Ba/Fe], with the difference reaching $-0.02$ dex (2.9\sigmc) at [Ba/Fe]~$= [1.2,1.5)$. The RGB and MS subsamples behave differently: both show small negative Mg differences at low [Ba/Fe] (reaching $-0.01$ dex at 15\sigmc~and 13\sigmc, respectively), but these become positive at high [Ba/Fe], reaching $+0.02$ dex (5.5\sigmc) for RGB stars and remaining below $\approx+0.005$ dex (1.6\sigmc) for MS stars. For [Fe/H], the HOT difference is positive in every bin where [Ba/Fe]~$\geq 0.6$, implying mild Fe enhancement among the Ba-rich stars, though no bin exceeds 1.8\sigmc. The RGB difference is significantly positive at low [Ba/Fe] (3.5--19.6\sigmc) but becomes consistent with zero for [Ba/Fe]~$\geq 0.7$, and the MS difference is slightly negative throughout (1.0--4.1\sigmc). Given the distinct behavior of the HOT subsample, the mild depletions observed for Mg, Ca, and Sc and tentative enhancement for Fe may be remnants of a stronger levitation signature that is suppressed by our matching procedure. We consider the consequences of removing the abundances as matching parameters in Section \ref{sec:discussion:hot}.

\subsection{UV excess} \label{sec:results:uvex}

In the binary mass transfer scenario of Ba enrichment, the AGB star that donated \sproc~rich material will subsequently evolve into a white dwarf (WD). Though difficult to detect at optical wavelengths, where light from the Ba-enriched MS/RGB companion dominates, a hot WD can still contribute significant flux in the ultraviolet (UV). Ba-rich stars with hidden WD companions may therefore appear UV-bright relative to otherwise similar stars, making UV excess a useful diagnostic of post-mass-transfer systems. The strength of the UV signature will depend both on the age of the WD, as older WDs are cooler and produce less UV flux, and the spectral type of the Ba-rich companion, which sets the baseline UV emission that the WD flux must stand out against.

To search for signatures of UV excess among our Ba-rich stars, we use FUV and NUV photometry from GUVcat, a comprehensive catalog of sources observed by the GALEX satellite \citep{martin2005, morrissey2007, bianchi2017}. 166,343 (51\%) of the GALAH sources in our high-quality catalog match to GUVcat (see Section \ref{sec:data:galex}), including 45,131 Ba-rich stars in our matched catalog. The majority of these sources were only detected in the NUV band; only 11,331 sources, including 4379 matched Ba-rich stars, have valid FUV detections. This significantly reduces the number of stars available for use in our Monte Carlo analysis. After neighborhood trimming, 43,837 Ba-rich stars are included in the NUV analysis and 3892 Ba-rich stars are included in the FUV analysis, with median neighborhood sizes of 72 and 31, respectively. Only the MS and HOT subsamples have enough matched pairs with valid FUV magnitudes to be analyzed as a function of [Ba/Fe]; the RGB subsample is reduced to fewer than 15 Ba-rich stars per bin for [Ba/Fe]~$< 0.7$ and 0 stars per bin above that.

Because our matching procedure does not explicitly require similarity in distance, extinction, or luminosity, a comparison of apparent UV magnitudes will be sensitive to broadband differences in brightness between the Ba-rich and doppelganger samples. We observe such differences in our matched catalog. Among stars with valid NUV magnitudes, Ba-rich RGB stars are 0.03--0.36 mag brighter than their doppelgangers in Gaia G in every [Ba/Fe] bin, and Ba-rich MS stars are 0.02--0.08 mag brighter in Gaia G for [Ba/Fe]~$< 0.5$. These offsets are comparable in size to the corresponding differences in NUV magnitudes. We therefore compare UV--optical colors, using Gaia \code{phot\_g\_mean\_mag} as our optical reference, to remove the effects of distance and luminosity and isolate differences in the shape of each star's spectral energy distribution. We do not correct these colors for extinction, but we note that Ba-rich RGB and MS stars have slightly higher mean $E(B-V)$ than their doppelgangers at low [Ba/Fe]. Applying our Monte Carlo procedure to the GALAH $E(B-V)$ values, we measure a mean Ba-rich--doppelganger difference of up to 0.027 mag for [Ba/Fe]~$< 0.7$ in the RGB subsample and up to 0.014 mag for [Ba/Fe]~$< 0.5$ in the MS sample. At higher [Ba/Fe], the differences are consistent with zero. Because extinction makes stars redder, we note that any blue offsets we measure in these ranges likely underestimate the intrinsic color differences.

\begin{figure*}
    \centering
    \includegraphics[width=\linewidth]{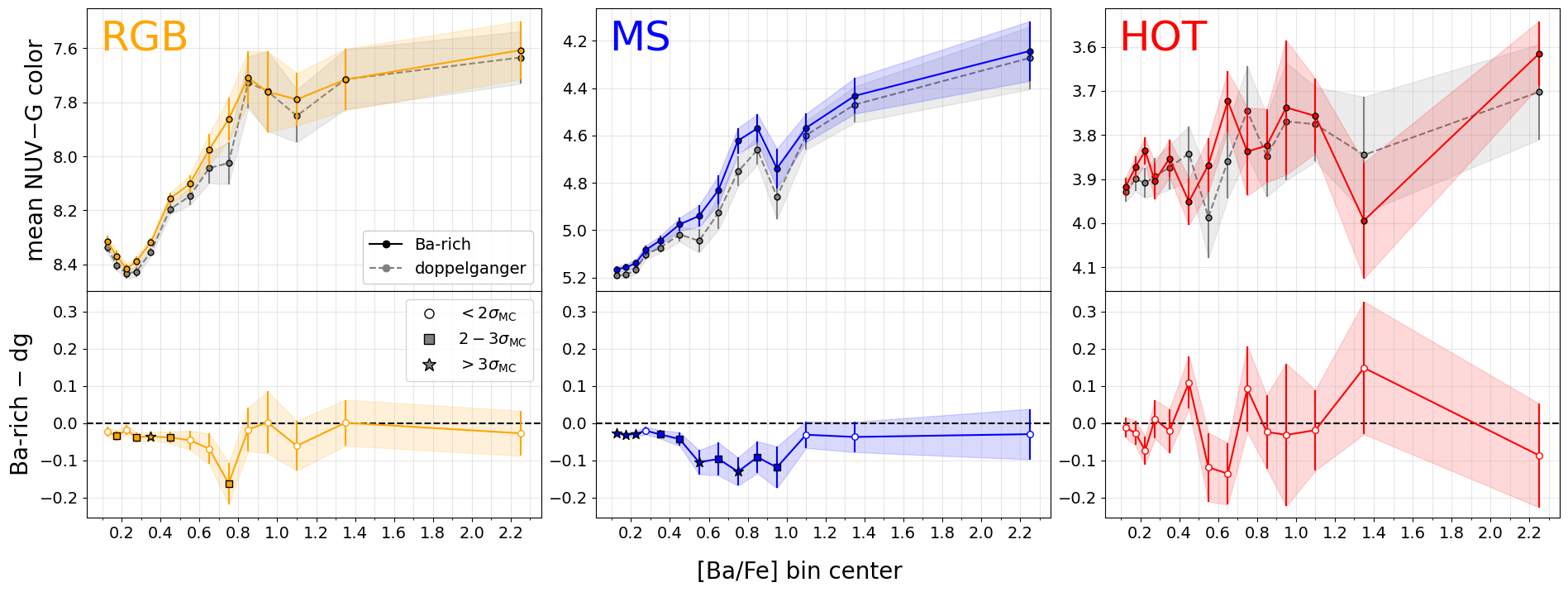}
    \caption{Results from our Monte Carlo analysis of NUV$-$G colors. See Figure \ref{fig:mc_ruwe} for a general explanation of the different curves and symbols. Here, negative Ba-rich--doppelganger differences indicate that Ba-rich stars tend to be bluer than their doppelgangers. We find tentative evidence for NUV excess among RGB and MS Ba-rich stars with intermediate [Ba/Fe].}    
    \label{fig:mc_nuv}
\end{figure*}

\begin{figure*}
    \centering
    \includegraphics[width=0.7\linewidth]{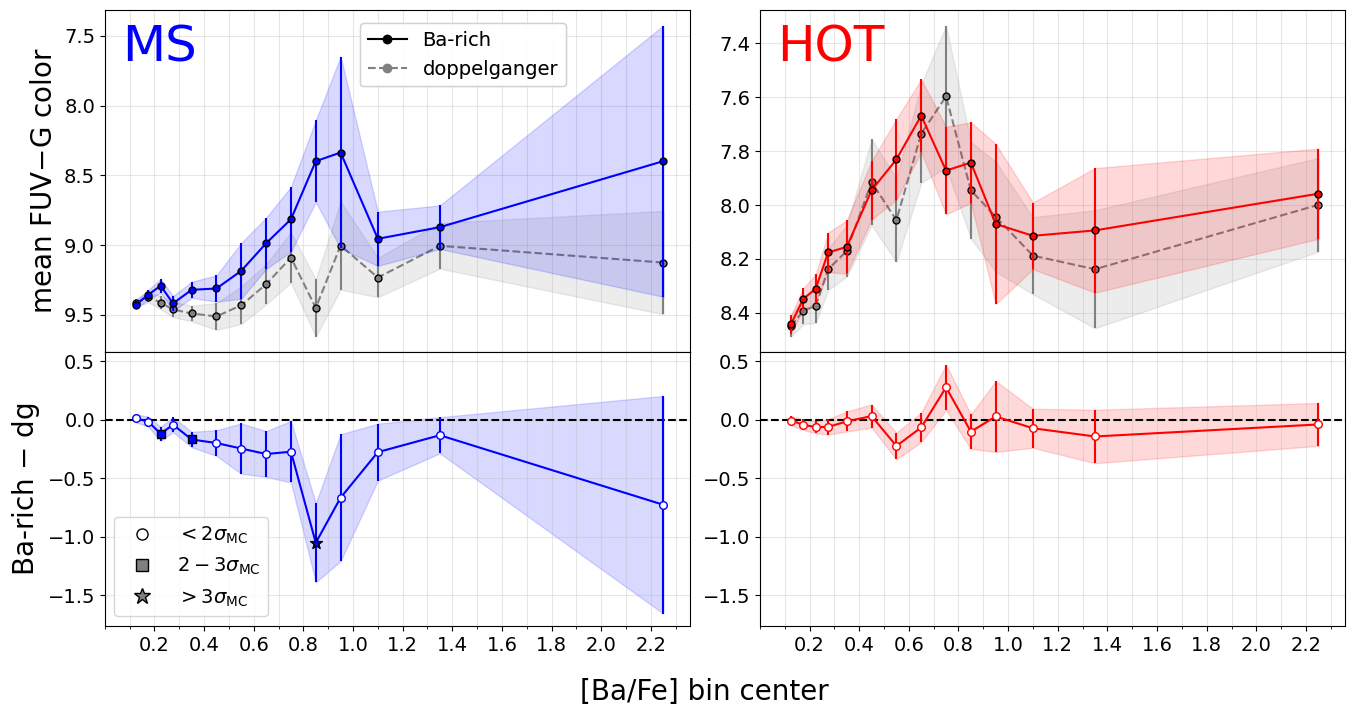}
    \caption{Results from our Monte Carlo analysis of FUV$-$G colors. See Figure \ref{fig:mc_ruwe} for a general explanation of the different curves and symbols. As in Figure \ref{fig:mc_nuv}, negative Ba-rich--doppelganger differences indicate that Ba-rich stars tend to be bluer than their doppelgangers. We find tentative evidence for FUV excess among MS Ba-rich stars with intermediate [Ba/Fe], lending additional support to the NUV trend shown in Figure \ref{fig:mc_nuv}.}    
    \label{fig:mc_fuv}
\end{figure*}

We use our Monte Carlo procedure to compare the NUV$-$G and FUV$-$G distributions of the Ba-rich and matched Ba-normal samples, adopting the mean as our summary statistic. Figures \ref{fig:mc_nuv} and \ref{fig:mc_fuv} show the results of this analysis. Negative values for the Ba-rich--doppelganger difference indicate that the Ba-rich stars are typically bluer than their doppelgangers (i.e. brighter in the UV relative to the optical), while positive values indicate that they are redder.

In the RGB subsample, we find that Ba-rich stars are slightly bluer than their doppelgangers in NUV$-$G at low-to-intermediate [Ba/Fe]. The Ba-rich--doppelganger difference ranges from $-0.02$ to $-0.07$ mag for [Ba/Fe]~$< 0.7$, with significances of 1.3--3.2\sigmc~and an increasing trend for $0.2 \leq$~[Ba/Fe]~$< 0.8$. The signal peaks in magnitude at [Ba/Fe]~$= [0.7,0.8)$, reaching $-0.16$ mag (2.9\sigmc) before weakening to become consistent with 0 at higher [Ba/Fe]. For [Ba/Fe]~$\geq 0.8$, the magnitude of the difference ranges from 0.001 to 0.06, and no bin exceeds 1\sigmc. This is likely driven in part by smaller sample sizes: at and above $[0.7,0.8)$, each bin has fewer than 200 RGB stars with valid NUV$-$G colors.

In the MS subsample, we find that Ba-rich stars are bluer than their doppelgangers in NUV$-$G in every [Ba/Fe] bin. The difference ranges from $-0.02$ to $-0.04$ mag for [Ba/Fe]~$< 0.5$, where it is significant at the 1.9--5.8\sigmc~level, before increasing to values of $-0.09$ to $-0.13$ mag for $0.5 \leq$~[Ba/Fe]~$< 1.0$ (2.1--3.5\sigmc). Aggregating these 5 bins, we find an average color difference of $-0.11$ mag that is significant at the 5.8\sigmc~level. This trend vanishes in our three highest bins ([Ba/Fe]~$\geq 1.0$), where the difference decreases to $\approx -0.03$ mag and is consistent with zero ($<$\sigmc).

In the HOT subsample, we find no evidence for a difference in NUV$-$G colors between Ba-rich and Ba-normal stars. The NUV$-$G difference is consistent with zero across the full [Ba/Fe] range, with no bin exceeding 2\sigmc. The results are also quite noisy, with the sign of the difference varying from bin to bin. This is likely driven by small sample sizes, as each bin where [Ba/Fe]~$> 0.3$ contains an average of just 31 HOT stars with valid NUV$-$G colors.

The NUV flux of MS and HOT stars includes a substantial photospheric contribution, which reduces the contrast of any UV excess against the Ba-rich star's own emission. We therefore also examine FUV$-$G, where the lower photospheric contribution from the Ba-rich star should make hot WD companions easier to identify. For MS stars, the FUV$-$G difference follows a similar pattern to NUV$-$G, but with a larger amplitude. The difference is negative in every bin except the lowest. It ranges from $-0.04$ to $-0.20$ mag for $0.2 \leq$~[Ba/Fe]~$< 0.5$, where two of four bins are significant at $\geq 2$\sigmc, and from $-0.25$ to $-1.05$ mag for $0.5 \leq$~[Ba/Fe]~$< 0.9$, where each bin contains fewer than 50 Ba-rich stars and only one ([Ba/Fe]~$= [0.8,0.9)$) exceeds 2\sigmc. Aggregating the five bins where $0.5 \leq$~[Ba/Fe]~$< 1.0$, we find a mean difference of $-0.42$ mag that is significant at the 3.5\sigmc~level. This weak trend vanishes in our three highest bins, where the difference is consistent with zero ($\leq 1.2$\sigmc). Aggregating across the highest bins does not meaningfully increase the significance.

In the HOT subsample, all bins except the four lowest ($0.1 \leq$~[Ba/Fe]~$< 0.3$) contain fewer than 100 Ba-rich stars with valid FUV magnitudes, with an average of just 24 stars per bin. As in the NUV, the FUV$-$G difference is consistent with zero across the full [Ba/Fe] range, with no bin exceeding 2.0\sigmc.


\section{Discussion} \label{sec:discussion}

Our results indicate that the origin of Ba enhancement in GALAH DR3 depends on both [Ba/Fe] and evolutionary state. Among RGB and MS stars, the binarity and abundance signatures of AGB mass transfer emerge above [Ba/Fe]~$\approx 0.6$ and dominate at high [Ba/Fe] (Section \ref{sec:discussion:rgb-ms:high}). At intermediate [Ba/Fe], these signatures are largely absent, and Ba-rich stars instead show features that point to spurious enhancement from chromospheric activity (Section \ref{sec:discussion:rgb-ms:intermediate}). HOT stars show different behavior across nearly every diagnostic, with slow rotation and abundance anomalies characteristic of radiative levitation (Section \ref{sec:discussion:hot}). We discuss each of these regimes below.

\subsection{RGB and MS stars} \label{sec:discussion:rgb-ms}

\subsubsection{AGB mass transfer at high [Ba/Fe]} \label{sec:discussion:rgb-ms:high}

At high [Ba/Fe], the properties of RGB and MS Ba-rich stars are most consistent with AGB mass transfer. Two independent lines of evidence support this conclusion: an excess of binaries among Ba-rich stars, and coherent enhancement in the neutron-capture elements without the signatures of radiative levitation. 

\noindent\\
\textbf{Binary excess among Ba-rich stars:} Both of our binarity indicators show an excess of binaries among Ba-rich stars at high [Ba/Fe]. These excesses also emerge at similar [Ba/Fe] for both MS and RGB stars, implying that the orbital parameter distributions of binaries in the two subsamples are not substantially different. For \deltaruwe~(Section \ref{sec:results:ruwe}), the distance-corrected Ba-rich--doppelganger $f_{\mathrm{RUWE}}$ difference first becomes positive at [Ba/Fe]~$= [0.6,0.7)$ for MS stars and $[0.7,0.8)$ for RGB stars. The signal strengthens with [Ba/Fe], reaching 5.0\sigmc~(RGB) and 6.3\sigmc~(MS) in the highest bin, where nearly 80\% and 40\% of MS and RGB Ba-rich stars have \deltaruwe~$> 0$, respectively. The \rvs~results (Section \ref{sec:results:rvs}) show a similar trend. The Ba-rich--doppelganger $f_{\mathrm{RV}}$ difference turns positive in the same [Ba/Fe] bins as $f_{\mathrm{RUWE}}$ -- $[0.6,0.7)$ for MS stars and $[0.7,0.8)$ for RGB stars -- and increases monotonically thereafter, reaching 2.8--8.8\sigmc~significance in the three highest bins. In the highest bin, $\approx$40\% of Ba-rich stars in both samples have \rvs~$> 2$. 

\begin{figure*}
    \centering
    \includegraphics[width=\linewidth]{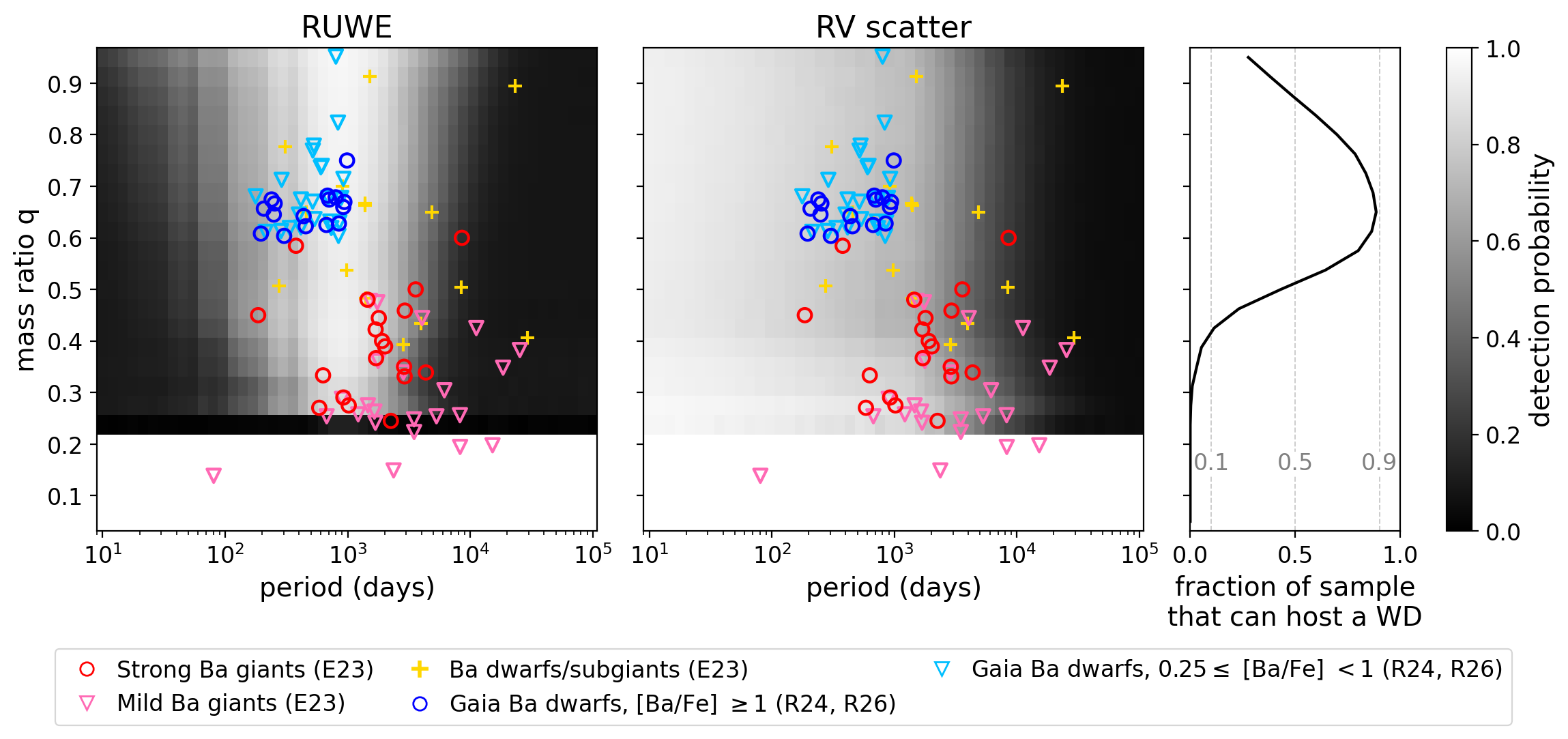}
    \caption{Recovery fractions for injected white dwarf companions using \deltaruwe~(left) and \rvs~(center), pooled over all [Ba/Fe] bins and evolutionary states. Each cell gives the probability that a companion with the given period and mass ratio $q$ exceeds our detection thresholds, averaged over random orbital orientations and over all simulated stars for which that combination is physically possible. Because white dwarf masses span only $\approx$0.55--1.0 \MSun, each star can host companions over only a narrow range of $q$. Low-$q$ and high-$q$ rows correspond to massive and low-mass primaries respectively, and no simulated star can host a companion with $q \leq 0.2$. The right panel shows the fraction of the full sample for which each $q$ is possible. Known barium stars are overplotted on the left and center panels as colored points. These include both the Ba star systems with dynamical white dwarf masses from \citet{escorza2023}, excluding two systems the authors flag as unreliable, and the Gaia-selected Ba dwarfs of \citet{rekhi2024, rekhi2026}. For the giants, we adopt the mild/strong classifications assigned by \citet{jorissen2019}. \citet{rekhi2024, rekhi2026} do not classify their Ba dwarfs as mild or strong, so we assign these labels ourselves using their reported abundances, treating systems with $0.25 < $~[Ba/Fe]~$< 1.0$ as mild and those with [Ba/Fe]~$\geq 1.0$ as strong.}   
    \label{fig:sensitivity}
\end{figure*}

To determine which binary architectures these metrics can actually detect for our stars, we ran a suite of simulations using the \code{gaiamock} code. To limit computational cost, we constructed a representative set of Ba-rich prototype stars spanning the [Ba/Fe], parallax, $G$-magnitude, and mass distributions of our full matched catalog, weighting each prototype by the number of stars it represents. Assuming that these stars were the primaries of unresolved binaries, we injected white dwarf companions on circular orbits across a grid of orbital periods $P$ (10--$10^5$ days) and mass ratios $q$ (0.05--0.95), sampling 100 random orbital orientations and phases at each grid point. Companion masses and luminosities were derived from the \citet{cummings2018} initial--final mass relation and the \citet{bedard2020} DA cooling tracks to be consistent with the BSTEP age of the mock system. For the mass of the primary star $m_1$, we adopted the BSTEP masses provided in GALAH DR3. $q$--$m_1$--age combinations where the simulated companion would not be massive enough to evolve off the main sequence by the present day, which included all combinations where $q \leq 0.2$, were skipped. For each successful realization, we predicted the photocenter motion and the RVs that Gaia and GALAH would have measured. The simulated GALAH RV was computed at the epoch of each star's actual GALAH observation. The Gaia RV was computed differently, as Gaia DR3 only reports the number of RV epochs (\code{rv\_nb\_transits}) and their total time baseline (\code{rv\_time\_duration}), not individual epochs. To address this, we picked a random start time within the DR3 observing period, randomly drew the appropriate number of epochs from the appropriate baseline, computed the RVs at each epoch, and took the median RV as the simulated Gaia RV. We repeated this procedure for 10 randomly-drawn sets of Gaia epochs per orbit, giving 1000 RV realizations at each grid point. Finally, we computed \deltaruwe~and \rvs~exactly as in Sections \ref{sec:results:ruwe} and \ref{sec:results:rvs}, and recorded the fraction of realizations exceeding our detection thresholds. The results of these simulations are shown in Figure \ref{fig:sensitivity}.

Our recovery fractions are highest for systems with periods between 10 and $\approx$4000 days, with negligible dependence on mass ratio. As expected from Equations \ref{eq:photocenter} and \ref{eq:rv_semiamplitude}, \deltaruwe~is more sensitive to wider systems, with sensitivity peaking near 1000 days, while \rvs~is more sensitive to closer systems, with sensitivity peaking at the shortest period we probe (10 days). This recovered region overlaps well with the orbital parameters of known barium stars (colored points in Figure \ref{fig:sensitivity}). The Gaia-selected systems of \citet{rekhi2024, rekhi2026} lie entirely within our high-recovery region, as expected given that Gaia RUWE forms the basis of our \deltaruwe~metric. Many of the radial-velocity-selected systems of \citet{escorza2023} also lie in the high-recovery region, though the sample also extends to longer periods, where our sensitivity declines. Four \citet{escorza2023} systems fall at $q < 0.2$, outside the range of our simulations. Of these, three have barium star masses of 3.9--4.5 \MSun, well above the 99th percentile of the BSTEP masses of our RGB Ba-rich stars (2.3 \MSun), though not necessarily implausible as corroborated by recent asteroseismic measurements \citep{sarmah2026}. The fourth, HD 18182, has a typical giant mass (1.8 \MSun) but a poorly constrained white dwarf mass ($0.35 \pm 0.35$ \MSun), so its $q$ may be underestimated.

\noindent\\
\textbf{Coherent enhancement in neutron-capture elements:} The abundance results (Section \ref{sec:results:elements}) provide an independent line of support for the AGB mass transfer scenario. At intermediate-to-high [Ba/Fe], Ba-rich stars show coherent enhancement in the other well-measured neutron-capture elements (Y, Zr, La, Ce, Nd, and Sm). This enhancement grows with [Ba/Fe], reaching 0.8--1.3 dex for RGB stars and 0.3--0.8 dex for MS stars in the highest [Ba/Fe] bin (excluding Eu). Eu, the least enhanced neutron-capture element in the AGB yields of \citet{karakas2016, karakas2018}, is also the least enhanced in our sample, reaching 0.30 dex for RGB stars and showing a similarly weak, but noisier trend in MS stars. Both subsamples also lack the C, Ca, and Sc depletions that are indicative of radiative levitation. MS Ba-rich stars are enhanced in C by up to 0.32 dex, and the Ca and Sc differences for both subsamples remain below $\approx$0.1 dex at all [Ba/Fe], unlike those of HOT Ba-rich stars (see Section \ref{sec:discussion:hot}). Though anomalies in any individual element can be caused by a variety of mechanisms, the combination of these signatures is much more consistent with AGB mass transfer than radiative levitation.

For a more detailed comparison, we fit diluted AGB yields to the neutron-capture abundance pattern of each RGB Ba-rich star in our three highest [Ba/Fe] bins ([Ba/Fe]~$\geq 1.0$). We restrict this analysis to RGB stars because the detection bias described in Section \ref{sec:results:elements} affects the doppelganger baselines for most neutron-capture elements in the MS and HOT subsamples. We additionally require valid abundances for Ba, Y, and at least four out of the other six well-represented neutron-capture elements (Zr, La, Ce, Nd, Sm, and Eu). Each star meeting these requirements is modeled as a mixture of its doppelgangers' composition and a mass fraction $f$ of AGB ejecta. Following \citet{cseh2022}, the diluted abundance of each element is then:
\begin{equation}
    [{\rm X/Fe}]_{\rm dil} = \log_{10}[(1-f)\,10^{[{\rm X/Fe}]_0} + f\,10^{[{\rm X/Fe}]_{\rm AGB}}].
\end{equation}
Because AGB nucleosynthesis leaves Fe essentially unchanged, an element with net yield $y_{\rm X} = [{\rm X/Fe}]_{\rm AGB} - [{\rm X/Fe}]_0$ has a predicted Ba-rich--doppelganger difference of $\Delta_{\rm X} = \log_{10}[1 + f(10^{y_{\rm X}} - 1)]$, which we refer to as the diluted yield. For each star, we fit the differences for Zr, La, Ce, Nd, Sm, and Eu simultaneously, using the \citet{karakas2016, karakas2018} models at the grid metallicity nearest to the star's [Fe/H]. For the uncertainty on each element, we adopt the scatter of the star's doppelgangers, plus a systematic uncertainty of 0.15 dex. Each fit has two free parameters ($f$ and the polluter mass), so a star with $N$ fitted elements has $\nu = N - 2$ degrees of freedom. To measure residuals for a given element, we refit with that element excluded and record how far it falls from the prediction of the others.

When all eight elements are fit together, the fits are poor, with a median reduced chi-squared of $\chi^2_\nu = 3.1$ ($\nu = 6$ for stars with all eight elements). To identify the source of this discrepancy, we refit with each element excluded in turn. Excluding Ba produces the most improvement (median $\chi^2_\nu = 2.2$), followed by Ce (2.6) and Y (2.9). We then refit with both Ba and one additional element excluded, and find that excluding Ba and Y produces the best fits, with median $\chi^2_\nu = 1.2$ compared to 1.9--2.8 for all other combinations. The next best combination is Ba and Ce (median $\chi^2_\nu = 1.9$), confirming that Ce is a secondary cause of the discrepancy. Informed by these results, we exclude Ba and Y from all fits and measure their residuals against the remaining elements alone. Because our samples are defined by [Ba/Fe], we also verified that the Ba baseline of our RGB doppelgangers is not biased low by construction. Their mean [Ba/Fe] in the highest bin ($-0.05$ dex) matches the mean of a left-sided Gaussian fit to the [Ba/Fe] distribution of all RGB stars at similar metallicity ($-0.05$ dex), so we conclude that the Ba-rich--doppelganger Ba difference is a fair measure of Ba enhancement.

\begin{figure*}
    \centering
    \includegraphics[width=\linewidth]{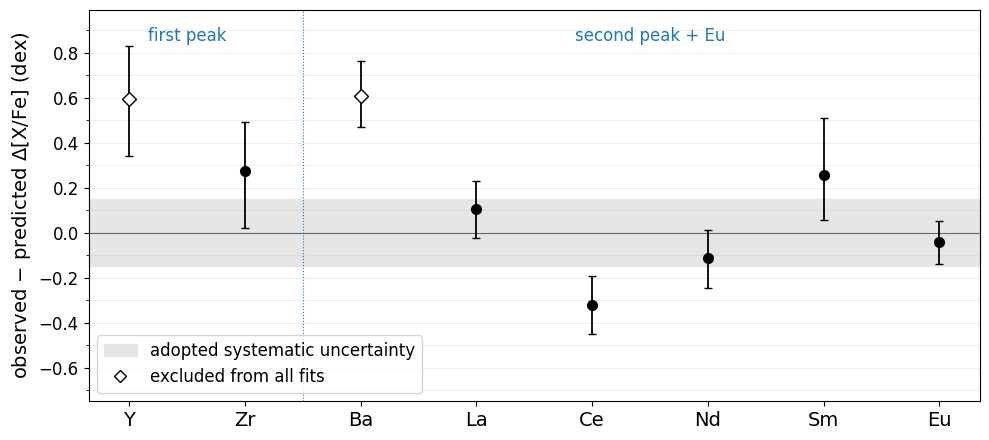}
    \caption{Comparison between the neutron-capture abundances of RGB Ba-rich stars with [Ba/Fe]~$\geq 1.0$ and diluted AGB yields from \citet{karakas2016, karakas2018}. For each star, the Ba-rich--doppelganger differences for Zr, La, Ce, Nd, Sm, and Eu are fit using the models at the metallicity nearest to the star's [Fe/H]. Filled circles show the residual for each fitted element, derived by excluding each element from the fit in turn. Open diamonds show the residuals for Ba and Y, which are excluded from all fits. Points and error bars show the median and 16th--84th percentiles of the residuals across stars. The shaded band shows the $\pm$0.15 dex systematic uncertainty adopted in the fit. Ba and Y are consistently underpredicted, and Ce consistently overpredicted, by the models relative to our observations.}
    \label{fig:agb_residuals}
\end{figure*}

Figure \ref{fig:agb_residuals} shows the results for the 547 Ba-rich RGB stars that satisfy our abundance requirements. With Ba and Y excluded, the remaining six elements are broadly consistent with the diluted yields, with a median $\chi^2_\nu$ of 1.2. La, Nd, and Eu are reproduced to within $\approx$0.1 dex, while Zr, Sm, and Ce show modest offsets of $+0.27$, $+0.25$, and $-0.32$ dex, respectively. In contrast, Ba and Y are underpredicted by $\approx$0.6 dex in nearly every star.  

These results are robust to our choice of models and systematic uncertainty. The overenhancement of Ba and Y is unlikely to be an artifact of our sample selection, since the Ba baseline is unbiased and Y plays no role in our selection. Both elements are measured from the strongest neutron-capture lines in the GALAH wavelength range, so systematic effects specific to strong lines, such as saturation or sensitivity to microturbulence, may contribute. Alternatively, this discrepancy may point to limitations in the relative Ba and Y yields of the AGB models, or contributions from other nucleosynthetic processes (such as the \iproc; see e.g. \citealt{choplin2021, choplin2024}).

\noindent\\
\textbf{On the lack of a UV excess signature:} Although we do not find evidence for UV excess among RGB or MS Ba-rich stars for [Ba/Fe]~$> 1.0$ (Section \ref{sec:results:uvex}), this result is not necessarily in tension with the AGB mass transfer scenario. In order for an unresolved white dwarf companion to produce a UV excess that is detectable against the light of an MS or RGB primary, the white dwarf must be hot and therefore relatively young. Past UV excess searches have often returned null results \citep[e.g.,][]{dominy1983, north1991}. In a notable exception, \citet{bohmvitense2000} found evidence for white dwarf companions to five barium giants, with temperatures of 10,000--12,000 K for an assumed mass of 0.6 \MSun, which correspond to cooling ages of only $\approx$0.6 Gyr on DA cooling tracks \citep{bedard2020}. The BSTEP ages of our sample are much higher than this (Figure \ref{fig:bs_dg_param_match}), and arguments based on white dwarf cooling times and evolutionary timescales suggest that most barium giants were polluted while still on the main sequence \citep{bohmvitense2000, north2000, escorza2023}. In most cases, the WD companion is therefore expected to have faded below detectability, even in the UV. Where companions remain detectable, the FUV band is a much more effective discriminant than the NUV band, especially for dwarf Ba stars. The photospheres of low-mass dwarfs emit very little flux in the FUV, so a measurable FUV excess indicates an additional source of UV emission, such as a hot companion or chromospheric activity \citep{findeisen2011, wang2024}. However, only 3892 out of 105,685 matched Ba-rich stars (3.7\%) have valid GALEX FUV measurements after neighborhood trimming, compared to 43,837 (41\%) in the NUV, so our constraint is based almost entirely on the less favorable band. Taken together, the ages of our Ba-rich stars and the sparseness of our FUV coverage mean that a null result does not necessarily rule out a hidden population of white dwarf companions for our Ba-rich sample.

\subsubsection{Chromospheric activity at intermediate [Ba/Fe]} \label{sec:discussion:rgb-ms:intermediate}

Stars with $0.3 \lesssim$~[Ba/Fe]~$< 1.0$ would be classified as mild barium stars under most criteria adopted in the literature \citep{jorissen1998, jorissen2019}. However, stars below [Ba/Fe]~$\approx 0.6$ show weaker or absent signatures of AGB mass transfer compared to stars at higher [Ba/Fe], along with several features that point to other sources of Ba enhancement. Below, we describe each of these signatures in turn, and argue that they point to chromospheric activity as a source of spurious Ba enhancement.

\noindent\\
\textbf{No evidence for AGB mass transfer:} Our binarity indicators show no excess of binaries among RGB and MS Ba-rich stars at intermediate [Ba/Fe]. For \deltaruwe~(Section \ref{sec:results:ruwe}), the distance-corrected $f_{\mathrm{RUWE}}$ differences of both subsamples are mildly negative for $0.1 \leq$~[Ba/Fe]~$< 0.6$, ranging from $-0.009$ to $-0.073$ for RGB stars and $-0.040$ to $-0.096$ for MS stars. As discussed in Section \ref{sec:results:ruwe}, this deficit is driven by the doppelganger baseline, and its origin is unclear. However, the fraction of Ba-rich stars with \deltaruwe~$> 0$ is flat over the same [Ba/Fe] range in both subsamples (0.114--0.126 for RGB stars and 0.181--0.205 for MS stars), indicating that the unusual behavior of the doppelganger baseline is not suppressing a real excess. The \rvs~results (Section \ref{sec:results:rvs}) show a similar trend. For $0.1 \leq$~[Ba/Fe]~$< 0.6$, the $f_{\mathrm{RV}}$ differences are small and slightly negative, ranging from $-0.003$ to $-0.027$ for RGB stars and $-0.013$ to $0.000$ for MS stars. We emphasize that these results are not a consequence of small sample sizes, as the bins in this [Ba/Fe] range contain 3409--12,609 RGB and 686--4218 MS Ba-rich stars (Table \ref{tab:bafe_bin_pops}). Though the measured deficits are small in magnitude, they are often statistically significant (see Figures \ref{fig:mc_ruwe} and \ref{fig:mc_rvs}).

The absence of a signal is also not explained by the sensitivity of our metrics. Of the 26 Ba-enhanced MS+WD binaries identified by \citet{rekhi2024} with [Ba/Fe]~$> 0.25$, 18 are included in our MS subsample, and 11 of these would be classified as mild barium stars ($0.25 <$~[Ba/Fe]~$< 1.0$). All 18 systems have \deltaruwe~$> 0$, as expected given their selection from Gaia astrometric orbits, and 13 (72\%) also have \rvs~$> 2$. Our metrics are therefore successful in recovering known barium binaries at intermediate [Ba/Fe]. Repeating our \code{gaiamock} simulations separately for each [Ba/Fe] bin, we also find that our sensitivity at intermediate [Ba/Fe] is comparable to or slightly higher than our sensitivity at high [Ba/Fe]. Averaged over orbital periods of $10^2$--$10^4$ days, \deltaruwe~and \rvs~recover 90\% of simulated MS+WD binaries with $0.3 \leq$~[Ba/Fe]~$< 0.5$, compared to 89\% with [Ba/Fe]~$\geq 1.0$. For RGB stars, the corresponding fractions are 84\% and 77\%. The two metrics are complementary: \deltaruwe~recovers most companions to MS stars, while \rvs~is more effective for giants. If the Ba-rich stars in our intermediate-[Ba/Fe] bins had the same binary population as those in our highest-[Ba/Fe] bins, we therefore should have detected it.

We next consider whether binaries at intermediate [Ba/Fe] might be intrinsically harder to detect than those at high [Ba/Fe]. Mild barium stars extend to longer orbital periods than strong barium stars \citep{jorissen1998, jorissen2019}, and our recovery fractions decline sharply for periods above $\approx$4000 days (Figure \ref{fig:sensitivity}). In the sample of barium giants from \citet{escorza2023}, 39\% of mild systems exceed this threshold, compared to only 11\% of strong systems. We therefore used our simulations to estimate how often we would detect white dwarf companions on the orbits of mild vs strong barium giants.\footnote{We used only the barium giants from \citet{escorza2023} in this analysis. The Gaia-selected samples of \citet{rekhi2024, rekhi2026} were excluded because they are confined to $P \approx 100$--1000 days by construction.}
For each system, we took the recovery fraction at its orbital period, averaged over $q$ since recovery depends only weakly on mass ratio, and then took the mean of these values for the mild and strong samples. Companions with the period distribution of strong barium giants are recovered by \deltaruwe~in 76\% of our simulations and by \rvs~in 63\%, compared to 58\% and 49\% for mild barium giants. The longer periods of mild barium stars therefore reduce our sensitivity by factors of 0.77 in \deltaruwe~and 0.78 in \rvs, which are too small to explain the absence of a signal at intermediate [Ba/Fe]. Scaling the excesses in our [Ba/Fe]~$= [1.0,1.2)$ bin by these factors gives $\Delta f_{\mathrm{RUWE}} = 0.13$ (RGB) and 0.23 (MS) and $\Delta f_{\mathrm{RV}} = 0.09$ (both subsamples). In stark contrast, the differences we observe for $0.1 \leq$~[Ba/Fe]~$< 0.6$ are either consistent with zero or mildly negative. 

The abundance patterns of Ba-rich stars in this regime also suggest that their Ba enhancement is not genuine \sproc~enrichment. In the RGB subsample, the La, Ce, Nd, and Sm differences remain small for $0.3 \leq$~[Ba/Fe]~$< 0.7$, with a range of 0.00--0.12 dex compared to 0.95--1.28 dex in the highest bin. Zr and Eu remain within $\approx$0.02 dex of zero for [Ba/Fe]~$< 0.6$. The MS subsample shows similarly small differences for La, Ce, Nd, and Sm at intermediate [Ba/Fe], though these differences are likely compressed by detection biases (Section \ref{sec:results:elements}). Y is the sole exception in both subsamples, rising steadily from 0.09 to 0.31 dex for RGB stars and from 0.18 to 0.56 dex for MS stars over the same range.

To test whether these trends are consistent with AGB mass transfer, we compare the RGB results, which are unaffected by detection biases, to the diluted AGB yields described in Section \ref{sec:discussion:rgb-ms:high}. For each bin, we infer the amount of AGB material needed to reproduce the observed Ba difference, and use it to predict the differences for other elements. To be conservative, we apply the $\approx$0.6 dex excess of Ba relative to the yields found in our highest bins (Figure \ref{fig:agb_residuals}) as a constant offset to the Ba yields, reducing the predicted enhancement of other elements for a given Ba difference. We focus on La and Nd, the heavy neutron-capture elements best reproduced by the diluted yields in our highest bins. For $0.3 \leq$~[Ba/Fe]~$< 0.8$, the observed La and Nd differences are a factor of $\approx$2--6 smaller than expected. For example, at [Ba/Fe]~$= [0.4,0.5)$, the yields predict that AGB-enriched stars should show La and Nd enhancements of $\approx$0.15--0.16 dex, compared to observed values of 0.05 and 0.04 dex. This discrepancy decreases steadily with [Ba/Fe] to a factor of $< 2$ for $0.8 \leq$~[Ba/Fe]~$< 1.0$ before largely disappearing in the highest bins, consistent with an increasing proportion of AGB-enriched stars toward high [Ba/Fe]. Since standard GCE produces Ba alongside the other heavy neutron-capture elements, the near-absence of La, Ce, and Nd enhancement also argues against GCE as the main source of the Ba excess. Instead, the enhancement in this regime appears to be specific to Ba and Y.

\noindent\\
\textbf{A distinct population of fast rotators:} Despite the lack of binarity signals, both subsamples show an excess of fast rotators among Ba-rich stars at low-to-intermediate [Ba/Fe] (Section \ref{sec:results:vbroad}). In the MS subsample, the excess reaches 17--18\% of Ba-rich stars at $0.4 \leq$~[Ba/Fe]~$< 0.6$ and is accompanied by a shift of the full \vbroad~distribution, with a mean difference of up to 3.62 km/s. In the RGB subsample, the excess is smaller (0.5--3.4\%) and appears only in the fast-rotator fraction $f_{\mathrm{rot}}$.\footnote{The lack of a mean shift in the RGB subsample is not necessarily surprising, as giants rotate slowly enough that \vbroad~is likely dominated by macroturbulence (Section \ref{sec:results:vbroad}). As a result, modest differences in rotation will be hidden below a macroturbulence-driven floor, and only unusually fast rotators will become visible in our Ba-rich--doppelganger comparison.} 
In both subsamples, the excess fades above [Ba/Fe]~$\approx 0.8$ and is absent at [Ba/Fe]~$\geq 1.2$, where the binarity signals are strongest. The fast-rotator population and the mass-transfer population therefore appear to be largely distinct.

These fast-rotator excesses are also reflected in the Li abundances (Appendix \ref{appendix:elements}). Li is known to correlate with rotation in both dwarfs and giants, with faster-rotating MS stars retaining more Li \citep[e.g.,][]{bouvier2018} and Li-enriched giants occurring more often among rapid rotators \citep[e.g.,][]{drake2002}. In both of our subsamples, the Ba-rich--doppelganger Li difference rises to a peak of $\approx$0.3 dex for $0.4 \leq$~[Ba/Fe]~$< 0.7$ (5--16\sigmc) and fades at higher [Ba/Fe], closely tracking the fast-rotator excesses. The agreement between the two signals provides independent support for a genuine population of fast rotators in this regime.

If spin-up from mass transfer is responsible for the observed excess of fast rotators, we expect that the spun-up stars should also show an excess of binaries, even if the population is too small to affect the full-subsample \deltaruwe~and \rvs~results. This is not observed. Where the MS fast-rotator excess is strongest ($0.4 \leq$~[Ba/Fe]~$< 0.6$), the average fraction of Ba-rich MS stars with \rvs~$>2$ is 19\% for fast rotators (\vbroad~$> 1.5\bar{v}_{\mathrm{broad}}$) and 9\% for slow rotators --- but the same trend is observed among the MS doppelgangers, with fractions of 22\% and 11\%, respectively. The same fractions for the RGB subsample, calculated where the RGB fast-rotator excess is strongest ($0.6 \leq$~[Ba/Fe]~$< 0.8$), are 46\% (fast) vs. 14\% (slow) for Ba-rich stars, and 44\% vs 17\% for doppelgangers. The \deltaruwe~fractions show the same pattern in both subsamples. This argues against a Ba-enrichment-related mechanism as the cause of the fast-rotator excess, weakening the case for spin-up.

Since younger stars rotate faster, and GCE produces an anticorrelation between [Ba/Fe] and age \citep{delgadomena2017, bedell2018, magrini2018, kobayashi2020}, we next consider whether the fast-rotator excesses are produced by age differences between our matched samples. Comparing GALAH BSTEP ages with our Monte Carlo procedure, we find that Ba-rich stars are younger than their doppelgangers at all [Ba/Fe] in both subsamples. In the MS subsample, the age difference is largest ($\approx -1$ Gyr) at [Ba/Fe]~$< 0.4$ and $> 1.0$, and smallest ($-0.3$ to $-0.6$ Gyr) for $0.4 \leq$~[Ba/Fe]~$< 0.7$, where the fast-rotator excess peaks. To estimate how much of the \vbroad~signal these age differences can explain, we adopt the gyrochronology relation of \citet{mamajek2008} and predict the \vbroad~difference in each bin from its mean age, mean \vbroad, and Ba-rich--doppelganger age difference. For [Ba/Fe]~$< 0.3$, the predicted differences (0.5--1.1 km/s) are comparable to or larger than the observed values (0.2--1.3 km/s). At higher [Ba/Fe], however, the observed differences quickly outgrow the predictions, exceeding them by a factor of $\approx$2 at [Ba/Fe]~$= [0.3,0.4)$ and $\approx$4--7 for $0.4 \leq$~[Ba/Fe]~$< 0.8$. Youth can therefore explain the modest rotation differences at low [Ba/Fe], where the Ba enhancement is small enough to be attributed to GCE, but not the fast-rotator excess at intermediate [Ba/Fe]. In the RGB subsample, the age difference grows from $-0.35$ Gyr at [Ba/Fe]~$= [0.1,0.15)$ to $-1.56$ Gyr at $[0.6,0.7)$, peaking in the same range as the RGB fast-rotator excess. Because younger giants are also more massive, and more massive stars can retain more of their main-sequence rotation, age may contribute to the RGB signal. However, the RGB age difference remains $\approx -1.1$ to $-1.3$ Gyr at [Ba/Fe]~$\geq 1.0$, where there is no fast-rotator excess, so age cannot be the only factor.

In both subsamples, the fast-rotator excess also coincides with a UV excess (Section \ref{sec:results:uvex}). Ba-rich MS and RGB stars are bluer than their doppelgangers in NUV$-$G in nearly every [Ba/Fe] bin. For [Ba/Fe]~$< 0.5$, the differences are small, with values of $\approx -0.02$ to $-0.04$ mag in both subsamples. The MS excess is strongest for $0.5 \leq$~[Ba/Fe]~$< 1.0$, where the aggregated differences reach $-0.11$ mag (5.8\sigmc) in NUV$-$G and $-0.42$ mag (3.5\sigmc) in FUV$-$G. The RGB excess, which can only be measured in the NUV, peaks at [Ba/Fe]~$= [0.7,0.8)$ ($-0.16$ mag, 2.9\sigmc). Neither signal persists to high [Ba/Fe], where the differences are consistent with zero for [Ba/Fe]~$\geq 0.8$ (RGB) and [Ba/Fe]~$\geq 1.0$ (MS). Extinction cannot produce this excess, since Ba-rich stars are slightly more reddened than their doppelgangers (Section \ref{sec:results:uvex}). White dwarf companions are also an unlikely explanation, as the UV signal vanishes where the binarity signals are strongest. However, we cannot rule out some contribution from unresolved WDs, particularly given the large uncertainties on the FUV differences at high [Ba/Fe].

\noindent\\
\textbf{Support for chromospheric activity:} Many of the features that we observe at intermediate [Ba/Fe] can be naturally explained by chromospheric activity. Spectroscopic analyses of active stars systematically overestimate Ba abundances\footnote{Y abundances may also be inflated \citep{baratella2021}, though this is not yet conclusively established. This could partially, but not completely, explain the close coupling of Y and Ba that we observe in all evolutionary states and across the entire [Ba/Fe] range (see Section \ref{sec:results:elements}).}
while underestimating metallicity and \Teff, an effect attributed to inhomogeneous photospheric structure that is not captured by standard 1D model atmospheres \citep{reddy2017, spina2020, baratella2021, nordlander2024}. This is thought to explain the so-called barium puzzle in young open clusters, where Ba appears strongly enhanced while other heavy \sproc~elements are not \citep{dorazi2009, mishenina2015, dorazi2017, reddy2017, baratella2021}. 

In a sample selected on [Ba/Fe], this bias would preferentially scatter active stars across our selection threshold and into the Ba-rich sample, even if their true Ba abundances are normal. Because activity is driven by rotation, the displaced stars would also tend to be fast rotators, producing an fast-rotator excess among Ba-rich stars without a corresponding excess of binaries, just like we observe. In very young clusters, the apparent enhancement reaches up to $\approx$0.6 dex \citep{dorazi2009, baratella2021}, comparable to the [Ba/Fe] range in which our fast-rotator excesses are strongest. The known connection between rotation and Li would then account for the observed Li enhancement in the same range, and the fact that active stars tend to emit excess UV flux would account for the UV excess signal. We note that the MS UV excess extends beyond the peak of the fast-rotator excess, which may reflect the larger uncertainties at [Ba/Fe]~$\gtrsim 0.8$ and/or a modest contribution from white dwarf companions where the binarity signals begin to emerge.

To test this interpretation, we apply our Monte Carlo procedure to two independent tracers of magnetic activity, adopting the mean as our summary statistic. The first tracer is the $\log R'_{\mathrm{HK}}$ index from \citet{zhang2024}, which was measured from the Ca~\textsc{ii} H and K lines in LAMOST \citep{cui2012, zhao2012} spectra. The second tracer is the Gaia DR3 activity index (\code{activityindex\_espcs}), which is derived from the Ca~\textsc{ii} infrared triplet \citep{lanzafame2023}. These metrics are available for 1550 and 14,829 of our matched Ba-rich MS stars, respectively. The Gaia activity index is also available for 2460 of our matched Ba-rich RGB stars.

\begin{figure}
    \centering
    \includegraphics[width=\linewidth]{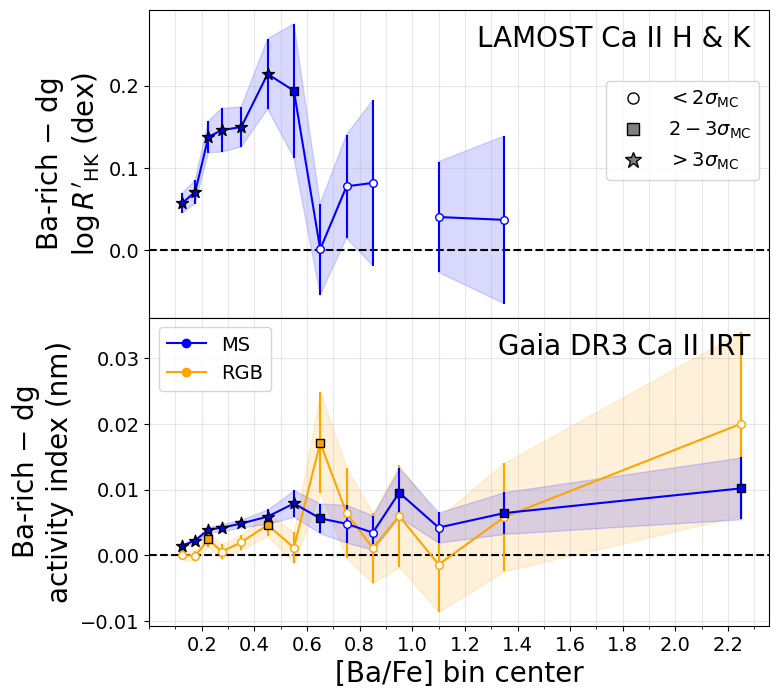}
    \caption{Results from our Monte Carlo analysis of two chromospheric activity indicators, using the mean as our summary statistic. See Figure~\ref{fig:mc_ruwe} for a general explanation of the different curves and symbols, but note that only Ba-rich--doppelganger differences are shown here. Top: The $\log R'_{\mathrm{HK}}$ index measured from LAMOST spectra of the Ca~\textsc{ii} H and K lines \citep{zhang2024}, which is available only for MS stars. Gaps correspond to bins with fewer than 3 Ba-rich stars, which we remove from our analysis. Bottom: the Gaia DR3 activity index derived from the Ca~\textsc{ii} infrared triplet \citep{lanzafame2023}, shown for both MS (blue) and RGB (orange) stars. Positive differences indicate that Ba-rich stars are more active than their doppelgangers. We find elevated activity among MS Ba-rich stars at intermediate [Ba/Fe] in both indicators, and no consistent signal among RGB stars.}
    \label{fig:activity}
\end{figure}

Both indicators point to elevated activity among MS Ba-rich stars at intermediate [Ba/Fe] (Figure \ref{fig:activity}). For $0.1 \leq$~[Ba/Fe]~$< 0.6$, the Ba-rich--doppelganger $\log R'_{\mathrm{HK}}$ difference is positive and significant at the 2.4--7.1\sigmc~level in every bin, rising from $+0.06$ dex at [Ba/Fe]~$= [0.1,0.15)$ to $+0.21$ dex at $[0.4,0.5)$. The Gaia index shows a similar trend over the same range, with differences of $+0.0015$ to $+0.0079$ nm (3.9--9.9\sigmc). These excesses closely track the MS fast-rotator excess. Above [Ba/Fe]~$= 0.6$, where the binarity signals emerge, the $\log R'_{\mathrm{HK}}$ difference is consistent with zero in all bins with $\geq$ 3 Ba-rich stars. The Gaia index remains mildly elevated in this range, though at lower significance ($\leq 2.5$\sigmc~in each bin).

Although these tests are limited by the small size of the LAMOST sample, they provide direct support for an excess of chromospherically active stars among MS Ba-rich stars at intermediate [Ba/Fe]. We are unable to perform a similar test for RGB stars, which are absent from the LAMOST sample and show no consistent signal in the Gaia index. However, the small size of the RGB fast-rotator excess ($\lesssim 0.034$) would make any shift in mean activity difficult to detect.

\noindent\\
Overall, our results suggest that Ba-rich stars at intermediate [Ba/Fe] are a mixture of populations. Below [Ba/Fe]~$\approx 0.6$, the sample is dominated by stars that have \textit{not} experienced mass transfer from an AGB companion. At the lowest [Ba/Fe], the faster rotation of Ba-rich MS stars is consistent with the younger ages expected from the [Ba/Fe]--age relation produced by GCE. Above [Ba/Fe]~$\approx 0.3$, an additional population of fast rotators emerges whose characteristics are most consistent with spurious Ba enhancement from chromospheric activity. This population is most prominent among MS stars, where its rotation far exceeds what age differences can explain; among RGB stars, the fast-rotator population is smaller, and its coincidence with younger, more massive giants suggests that age may also contribute. Above [Ba/Fe]~$\approx 0.6$, the contribution from AGB mass transfer grows steadily, and it dominates by [Ba/Fe]~$\approx 1.0$. Samples of barium stars selected on [Ba/Fe] alone are therefore likely to be heavily contaminated at $0.3 \lesssim$~[Ba/Fe]~$\lesssim 1.0$, and additional diagnostics, such as the abundances of other neutron-capture elements, binarity, or rotation, are needed to identify genuine mass transfer products in this regime.


\subsection{HOT stars} \label{sec:discussion:hot}

The HOT subsample behaves differently from the RGB and MS subsamples in nearly every property we consider. Rather than the binarity and \sproc~signatures that characterize cooler Ba-rich stars at high [Ba/Fe], HOT Ba-rich stars show slower rotation and abundance anomalies characteristic of radiative levitation.

The clearest of these signatures is rotation. The Ba-rich--doppelganger $f_{\mathrm{rot}}$ and mean \vbroad~differences of HOT stars decrease steadily from [Ba/Fe]~$= [0.6,0.7)$ onwards, reaching $-0.287$ (3.1\sigmc) and $-9.0$ km/s (3.2\sigmc) in the highest [Ba/Fe] bin (Section \ref{sec:results:vbroad}). Even at lower [Ba/Fe], where the differences are smaller in magnitude, the $f_{\mathrm{rot}}$ difference is negative in all [Ba/Fe] bins, and the mean \vbroad~difference is negative in 6 out of 7 bins. Slow rotation is a defining characteristic of Am/Fm stars, which are observed to have lower rotation rates than chemically normal A and F stars \citep{xiang2020}. It is also thought to be a prerequisite for the Am/Fm phenomenon, since rotationally induced mixing in faster rotators would erase the abundance anomalies produced by atomic diffusion \citep{michaud1970, charbonneau1991, abt1995}. This trend runs counter to the expectation for AGB mass transfer, which is expected to spin up the accreting star. 

The HOT abundance results are also consistent with radiative levitation, though weaker than expected. At intermediate-to-high [Ba/Fe], HOT Ba-rich stars are depleted in O, Ca, Sc, and Mg; mildly depleted in C; and tentatively enhanced in Fe relative to their doppelgangers (Section \ref{sec:results:elements}). This is the pattern expected for Am/Fm stars, and none of these anomalies are expected from AGB mass transfer. However, their amplitudes ($\lesssim 0.25$ dex) are several times smaller than those reported for Am/Fm stars. As discussed in Section \ref{sec:results:elements:caveats}, the inclusion of [Fe/H] and [Mg/Fe] in our matching procedure cancels part of the levitation signal. Selection likely contributes as well --- the most strongly levitated HOT stars are also the most likely to fall outside the [Fe/H] and [Mg/Fe] tolerances of the Ba-normal catalog and go unmatched (Section \ref{sec:methods:construction}) --- so our matched HOT sample may preferentially contain the least levitated stars. 

The neutron-capture elements present a more confusing picture (Section \ref{sec:results:elements:neutron}). Y is strongly enhanced in HOT Ba-rich stars, reaching 1.66 dex (24\sigmc) in the highest bin and tracking Ba closely, as expected under both radiative levitation and AGB mass transfer. In contrast, La and Sm, the only other heavy neutron-capture elements that are well-measured for HOT stars, do not track Ba and Y. Across the entire [Ba/Fe] range, the Ba-rich--doppelganger La difference is either consistent with zero or mildly negative, and the Sm difference is always consistent with zero. Since both AGB mass transfer and radiative levitation predict substantial enhancement in both elements, this result is difficult to explain with either mechanism. However, the baselines for both elements are also strongly inflated by detection biases, with mean doppelganger [X/Fe] of $\approx$1.1--1.3 dex for La and $\approx$0.7--0.8 dex for Sm, so we cannot determine whether the lack of enhancement is genuine.

To test how strongly our matching procedure suppresses levitation signatures, we repeat our analysis of the HOT subsample after removing [Fe/H] and [Mg/Fe] from our matching criteria. This increases the number of matched HOT Ba-rich stars from 3055 to 4414, and the median HOT neighborhood size from 40 to 185. The newly matched stars have a mean [Fe/H] of 0.09 dex and a mean [Mg/Fe] of $-0.32$ dex, compared to $-0.09$ and $-0.17$ dex respectively for the HOT Ba-rich sample as a whole. These mean offsets are significantly larger than our required matching tolerances (0.07 dex for [Fe/H] and 0.08 dex for [Mg/Fe]), so it is unsurprising that these stars did not match to doppelgangers under our standard procedure. The offsets also support the standard picture of radiative levitation, under which Fe is strongly enhanced and Mg is depleted. 

In this larger HOT subsample, we find that the Ba-rich--doppelganger [Fe/H] difference grows steadily with [Ba/Fe], from $\lesssim 0.05$ dex for [Ba/Fe]~$< 0.3$ to 0.36--0.49 dex for [Ba/Fe]~$\geq 0.8$, comparable to the Fe enhancements of $\approx$0.3--0.5 dex reported for Am/Fm stars \citep{fossati2007,fossati2008,gebran2010,catanzaro2019,mashonkina2024}. The C, O, Ca, and Sc depletions also strengthen substantially, reaching maxima of $-0.34$, $-0.59$, $-0.54$, and $-0.59$ dex respectively in the two highest [Ba/Fe] bins. However, removing [Fe/H] and [Mg/Fe] from our matching criteria also removes our control over metallicity, which affects nearly every other diagnostic. For example, HOT Ba-rich stars at high [Ba/Fe] become redder than their doppelgangers by up to $\approx$0.5 mag in both NUV$-$G and FUV$-$G, as expected from stronger line blanketing in more metal-rich atmospheres. The Zn enhancement described in Appendix \ref{appendix:elements} also strengthens, reaching $+0.64$ dex in the highest bin, well above the values expected from either mechanism. The slow-rotation signature weakens substantially, remaining significant only in the highest [Ba/Fe] bin, and the \deltaruwe~excess in our highest bins disappears, while the \rvs~results are largely unchanged. These changes may reflect the substantially different composition of the matched sample, but further investigation is beyond the scope of this paper. We therefore do not interpret these results in detail, but note that the Fe, O, Ca, and Sc results support the presence of a levitated population among HOT Ba-rich stars. 

Unlike the RGB and MS subsamples, HOT Ba-rich stars show no evidence for an excess binary population across most of the [Ba/Fe] range (Sections \ref{sec:results:ruwe} and \ref{sec:results:rvs}). This is consistent with \citet{xiang2020}, who found no excess RV variability among Ba-enhanced A and F stars in LAMOST relative to chemically normal stars. However, both binarity indicators are positive in our two highest bins. At [Ba/Fe]~$= [1.2,1.5)$ and $[1.5,3.0)$, the Ba-rich--doppelganger $f_{\mathrm{RUWE}}$ differences are $+20\%$ (1.3\sigmc) and $+46\%$ (2.8\sigmc), respectively, and the corresponding $f_{\mathrm{RV}}$ differences are $+12\%$ (1.2\sigmc) and $+12\%$ (1.4\sigmc). The HOT C differences are also mildly positive in these two bins ($+0.07$ dex at 1.4\sigmc~and $+0.09$ dex at 2.1\sigmc). Although each of these signals is weak on its own, together they suggest that AGB mass transfer may contribute to the HOT Ba-rich population at the highest [Ba/Fe].

Overall, these results suggest that a substantial fraction of HOT Ba-rich stars at intermediate-to-high [Ba/Fe] owe their Ba enhancement to radiative levitation rather than mass transfer, with AGB mass transfer potentially contributing only at the highest [Ba/Fe]. Because levitation can produce Ba enhancements comparable to those of classical Ba stars \citep{fossati2007,fossati2008,gebran2010,catanzaro2019,casamiquela2022,mashonkina2024}, samples of Ba stars selected on [Ba/Fe] alone should be treated with caution at \Teff~$\gtrsim 6500$ K.


\section{Conclusions} \label{sec:conclusions}

We have conducted a thorough investigation of the origins of Ba enhancement in GALAH DR3. Two mechanisms are commonly invoked to explain Ba enhancement beyond what is expected from Galactic chemical evolution (GCE). The first is binary mass transfer, in which a star accretes \sproc-enriched material from an asymptotic giant branch (AGB) companion star, which later evolves into a white dwarf. Stars polluted in this way are known as barium stars, and are typically divided into \textit{mild} and \textit{strong} categories at [s/Fe]~$= 1.0$ \citep{jorissen1998, jorissen2019}. The second mechanism is radiative levitation, in which radiation pressure lifts certain heavy elements (including Ba) to the stellar surface, raising their observable abundances without any external pollution. The best-known examples of this process are the Am/Fm stars, which are also characterized by slow rotation and distinctive depletions in elements such as Ca and Sc \citep[e.g.,][]{fossati2007, fossati2008, gebran2010, xiang2020}.

Rather than adopting a fixed threshold for identifying barium stars, we selected 105,685 stars with [Ba/Fe]~$> 0.1$ and compared each one to a set of \textit{doppelgangers} with normal Ba abundances ($-0.5 <$~[Ba/Fe]~$< 0.1$) and similar \Teff, \logg, [Fe/H], [Mg/Fe], and SNR. This allowed us to measure how Ba-rich stars differ from otherwise similar stars as a function of [Ba/Fe], from the modest enhancements produced by GCE ([Ba/Fe]~$< 0.3$) to the large enhancements of strong barium stars ([Ba/Fe]~$> 1.0$). Because each Ba-rich star can have many acceptable doppelgangers, we performed these comparisons with a Monte Carlo procedure, drawing a random doppelganger for each Ba-rich star in every iteration and resampling the Ba-rich stars to estimate uncertainties.

We performed this comparison separately for three evolutionary states: red giants (RGB; \logg~$< 3.6$, \Teff~$< 5500$ K), cool main-sequence stars (MS; \logg~$> 3.6$, \Teff~$< 6500$ K), and hot main-sequence stars (HOT; \Teff~$> 6500$ K). Our diagnostics included two indicators of binarity (Gaia RUWE and  GALAH/Gaia RV scatter), stellar rotation (GALAH \vbroad), 32 unique elemental abundances, and UV--optical colors (GALEX and Gaia photometry). To interpret our results, we also used the \code{gaiamock} code to simulate our sensitivity to hidden white dwarf companions, and compared our abundance results to the diluted AGB yields of \citet{karakas2016, karakas2018}. 

Our main findings are as follows:

\begin{enumerate}
    \item \textbf{AGB mass transfer dominates at high [Ba/Fe] for RGB and MS stars.} Both of our binarity indicators show an excess of binaries among Ba-rich RGB and MS stars that is strongest at [Ba/Fe]~$> 1.0$. The excess emerges at similar [Ba/Fe] in both subsamples ([Ba/Fe]~$\approx 0.6$--$0.8$), suggesting their binary populations are not substantially different within the range of orbits we are sensitive to. Ba-rich stars in this regime also show coherent enhancement in the other well-represented neutron-capture elements (Y, Zr, La, Ce, Nd, Sm, and Eu), and the abundances of RGB Ba-rich stars with [Ba/Fe]~$\geq 1.0$ are reasonably well reproduced by diluted AGB yields. The median abundances of La, Nd, and Eu differ from the yields by less than 0.15 dex, while Zr, Ce, and Sm differ by $\approx$0.3 dex. Ba and Y show the largest offsets, exceeding the yields by $\approx$0.6 dex. (The MS abundances show similar trends but are influenced by detection biases, and were therefore excluded from our yield comparison analysis.)

    \item \textbf{Most RGB and MS Ba-rich stars at intermediate [Ba/Fe] are not products of mass transfer.} Below [Ba/Fe]~$\approx 0.6$, neither binarity indicator shows an excess of binaries among Ba-rich RGB or MS stars. This is not a consequence of limited sensitivity. Our \code{gaiamock} simulations show that we would have detected a binary population like that of our highest [Ba/Fe] bins, even allowing for longer orbital periods among mild barium stars, and our metrics recover known mild barium stars in our sample. The abundances of these stars are also inconsistent with mass transfer. Their enhancement is largely specific to Ba and Y, with La and Nd differences among Ba-rich RGB stars $\approx$2--6 times smaller than those predicted by AGB yields. This result is robust to detection biases, which primarily affect MS and HOT stars. Although AGB mass transfer clearly operates in this regime, as demonstrated by our recovery of known mild barium stars, the lack of related signals suggests the fraction of mass transfer products is small compared to products of other enrichment mechanisms.
    
    \item \textbf{A population of fast rotators points to chromospheric activity in MS and RGB Ba-rich stars at intermediate [Ba/Fe].} For both the RGB and MS subsamples, we find an excess of fast rotators among Ba-rich stars with $0.1 \lesssim$~[Ba/Fe]~$\lesssim 0.8$, accompanied by enhanced Li abundances and bluer UV--optical colors. The Ba-rich fast rotators are not more likely to show binarity signatures than Ba-normal fast rotators, which argues against spin-up from mass transfer. Age differences also cannot account for the \vbroad~excess, even though Ba-rich MS stars are slightly younger than their doppelgangers. For [Ba/Fe]~$< 0.3$, the age difference is large enough to account for the faster rotation we observe, but for $0.4 \leq$~[Ba/Fe]~$< 0.8$, the observed rotation differences are a factor of $\approx$4--7 larger than the age difference can produce. Together, these features point to a source of Ba enhancement beyond the two mechanisms we set out to test. They are most consistent with spurious Ba enhancement from chromospheric activity, suggesting that this population may be a field analog of the barium puzzle in young open clusters.

    \item \textbf{Radiative levitation is a major source of Ba enhancement for HOT stars.} HOT Ba-rich stars rotate more slowly than their doppelgangers, and the average difference grows with [Ba/Fe], reaching $\approx$9 km/s in the highest bin. Because levitation enhances Fe and depletes Mg, our standard matching procedure suppresses its abundance signatures, but HOT Ba-rich stars still show mild depletions in O, Ca, and Sc. When we remove [Fe/H] and [Mg/Fe] from our matching criteria, these depletions reach up to $\approx -0.5$ to $-0.6$ dex, and Ba-rich stars become enhanced in Fe by up to $\approx$0.5 dex, comparable to the abundance anomalies observed in Am/Fm stars. HOT Ba-rich stars also show weak binarity and C signals in our highest bins, suggesting that AGB mass transfer may also contribute to their enrichment at high [Ba/Fe].
\end{enumerate}

Rather than relying on [Ba/Fe] alone, barium stars are usually identified from coincident enhancement in multiple \sproc~elements \citep[e.g.,][]{jorissen1998, decastro2016, jorissen2019}. Recent work using GALAH has also noted that Ba is difficult to measure reliably, and that some stars are strongly enhanced in one \sproc~element without being enhanced in others \citep{escorza2026}. Our results confirm that [Ba/Fe] alone is an unreliable indicator of AGB mass transfer and show how this unreliability depends on both [Ba/Fe] and evolutionary state. For RGB and MS stars, signatures of mass transfer emerge only above [Ba/Fe]~$\approx 0.6$, so samples selected on [Ba/Fe] in the range usually associated with mild barium stars ($0.3 \lesssim$~[Ba/Fe]~$< 1.0$) are likely to be heavily contaminated. A substantial portion of this contamination comes from active fast rotators, which are not usually considered as contaminants in searches for barium stars. Identifying the less-strongly-polluted products of AGB mass transfer therefore requires combining multiple \sproc~elements with additional diagnostics, such as binarity and rotation. 

Direct indicators of chromospheric activity support our interpretation of the fast-rotator population. Among MS stars, both the LAMOST $\log R'_{\mathrm{HK}}$ index \citep{zhang2024} and the Gaia DR3 activity index \citep{lanzafame2023} are elevated in Ba-rich stars at intermediate [Ba/Fe] (Figure \ref{fig:activity}), where the fast-rotator excess is strongest. However, both tests have limitations. The LAMOST and Gaia indices are available for only $\approx$1.5\% and $\approx$10\% of our matched Ba-rich stars, respectively, and the LAMOST sample contains no giants. Activity measurements for larger samples, particularly for giants, would provide a more definitive test of the activity hypothesis and could help quantify how strongly active stars contaminate Ba-rich samples at intermediate [Ba/Fe].

Meanwhile, Gaia DR4 offers a timely opportunity to constrain the contributions of mass transfer at intermediate [Ba/Fe]. Our binarity indicators lose sensitivity at orbital periods beyond $\approx$4000 days, a range that includes many mild barium stars. Full orbital solutions could recover these systems, but they are currently available for only a small fraction of barium stars, and the Gaia DR3 non-single-star catalog includes solutions for just $\approx$4\% of our matched Ba-rich stars. DR4 will provide epoch astrometry for all sources and epoch RVs for bright stars. Its baseline will also be nearly twice that of DR3, extending our sensitivity to longer orbital periods. With these data, it will be possible to identify genuine mass-transfer binaries across the [Ba/Fe] range, and to compare the orbits of strong and mild barium stars within a single homogeneous sample. Such a comparison could resolve whether the degree of Ba enhancement depends on orbital properties, a question on which RV-selected and Gaia-selected samples have so far reached different conclusions \citep{jorissen2019, rekhi2026, yamaguchi2026}.


\section*{Acknowledgments}

We thank Catherine Manea for helpful discussions. AM thanks the LSST-DA Data Science Fellowship Program, which is funded by LSST-DA, the Brinson Foundation, the WoodNext Foundation, the Research Corporation for Science Advancement Foundation, and Kevin Wells; her participation in the program has benefited this work. 

This material is based upon work supported by the National Science Foundation Graduate Research Fellowship Program under Grant No. DGE-2437839. Any opinions, findings, and conclusions or recommendations expressed in this material are those of the author(s) and do not necessarily reflect the views of the National Science Foundation. MKN acknowledges support from ARC Discovery Grant DP260102813. ZO acknowledges that this research was supported by an Australian Government Research Training Program (RTP) Scholarship. SB acknowledges support from the Australian Research Council under grant number DE240100150.

This work made use of the Third Data Release of the GALAH Survey \citep{buder2021}. The GALAH Survey is based on data acquired through the Australian Astronomical Observatory, under programs: A/2013B/13 (The GALAH pilot survey); A/2014A/25, A/2015A/19, A2017A/18 (The GALAH survey phase 1); A2018A/18 (Open clusters with HERMES); A2019A/1 (Hierarchical star formation in Ori OB1); A2019A/15 (The GALAH survey phase 2); A/2015B/19, A/2016A/22, A/2016B/10, A/2017B/16, A/2018B/15 (The HERMES-TESS program); and A/2015A/3, A/2015B/1, A/2015B/19, A/2016A/22, A/2016B/12, A/2017A/14 (The HERMES K2-follow-up program). We acknowledge the traditional owners of the land on which the AAT stands, the Gamilaraay people, and pay our respects to elders past and present. This paper includes data that has been provided by AAO Data Central (\url{https://datacentral.org.au}).

This work has made use of data from the European Space Agency (ESA) mission \textit{Gaia} (\url{https://www.cosmos.esa.int/gaia}), processed by the \textit{Gaia} Data Processing and Analysis Consortium (DPAC, \url{https://www.cosmos.esa.int/web/gaia/dpac/consortium}). Funding for the DPAC has been provided by national institutions, in particular the institutions participating in the \textit{Gaia} Multilateral Agreement.

This work is based on observations made with the NASA Galaxy Evolution Explorer. GALEX is operated for NASA by the California Institute of Technology under NASA contract NAS5-98034. This research has made use of the VizieR catalogue access tool, CDS, Strasbourg, France (DOI: 10.26093/cds/vizier). The original description of the VizieR service was published in 2000, A\&AS 143, 23.

This research made use of the following software packages: Astropy \citep{astropy2013, astropy2018, astropy2022}, \code{gaiamock} \citep{gaiamock}, \code{GaiaUnlimited} \citep{castroginard2024}, Matplotlib \citep{matplotlib}, and NumPy \citep{numpy}.

The authors used Claude (Anthropic) in a supervised manner to assist with writing code for analysis and plotting. All code and resulting figures were reviewed and verified by the authors.

\section*{Data Availability}

The data used in this work are publicly available. GALAH DR3 \citep{buder2021} is available through AAO Data Central (\url{https://datacentral.org.au}), Gaia DR3 \citep{gaiadr3} through the Gaia Archive (\url{https://gea.esac.esa.int/archive/}), and the fov055 version of GUVcat \citep{bianchi2017} from \url{http://dolomiti.pha.jhu.edu/uvsky/uvsky_GUVcat.html}. 



\bibliographystyle{mnras}
\bibliography{paper} 



\appendix

\section{Additional abundance results} \label{appendix:elements}

\begin{figure*}
    \centering
    \includegraphics[width=\linewidth]{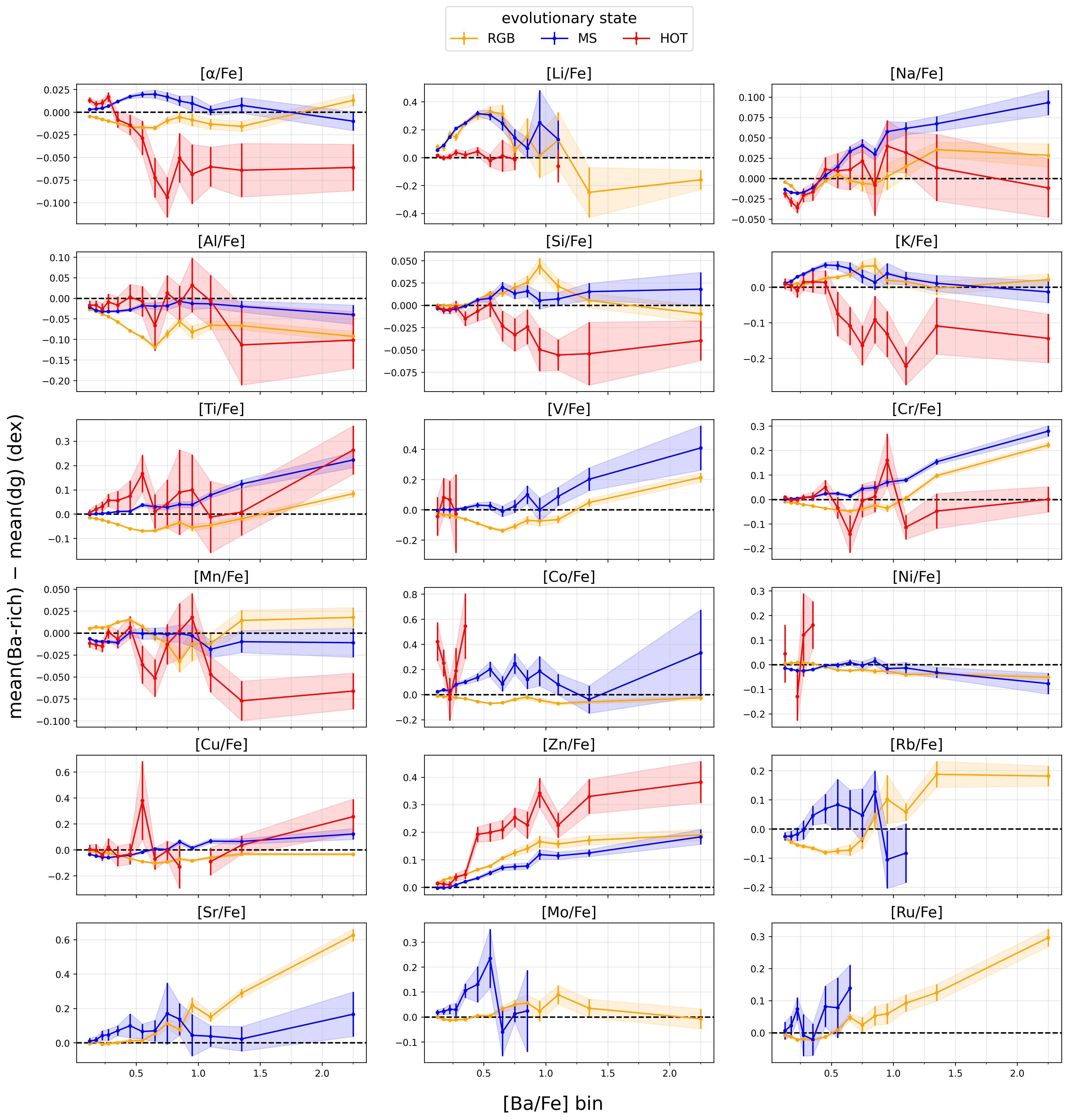}
    \caption{Same as Figure \ref{fig:elements_detail}, but for the 18 GALAH DR3 elements that we do not discuss in the main text. See appendix for detailed interpretation.}
    \label{fig:elements_appendix}
\end{figure*}

Figure \ref{fig:elements_appendix} shows the Ba-rich--doppelganger differences as a function of [Ba/Fe] for the elements not discussed in Section \ref{sec:results:elements}. These elements are excluded from the main text because they are either measured in too few of our stars ($\lesssim$ 30\%), are not predicted to be strongly affected by either of the enrichment mechanisms we consider, or are poorly constrained in observations of Am/Fm stars. We summarize the most notable trends below, but do not attempt to interpret them in detail. We note that the RGB results for Sr, Mo, and Ru, the MS results for Rb, Sr, Mo, Ru, and Co, and the HOT results for V, Co, Ni, and Cu are affected by detection biases as described in Section \ref{sec:results:elements}, which may artificially dilute the trends we observe.

Among the poorly measured neutron-capture elements, Sr and Ru show the clearest trends. Both are significantly enhanced at high [Ba/Fe] in the RGB subsample, reaching 0.63 dex (18\sigmc) for Sr and 0.30 dex (11\sigmc) for Ru in the highest bin. In the MS subsample, neither element shows a significant enhancement, though Ru is unavailable above [Ba/Fe]~$= 0.7$. Rb is also enhanced at high [Ba/Fe] in the RGB subsample, reaching 0.18 dex (5.2\sigmc) in the highest bin, while Mo is mostly consistent with 0 across the [Ba/Fe] range. Neither element shows a coherent trend in the MS subsample.

Several elements show offsets that are largest at intermediate [Ba/Fe] and fade or reverse at higher [Ba/Fe]. In both the RGB and MS subsamples, Li and K are enhanced over this range. Li shows the largest offsets, peaking at 0.33 dex (8\sigmc) at [Ba/Fe]~$= [0.5,0.6)$ for RGB stars and 0.32 dex (16\sigmc) at [Ba/Fe]~$= [0.4,0.5)$ for MS stars, before becoming consistent with zero for [Ba/Fe]~$\geq 0.7$. K peaks at 0.06 dex in both subsamples, at [Ba/Fe]~$=[0.4,0.5)$ for MS stars and [Ba/Fe]~$=[0.8,0.9)$ for RGB stars. In the RGB subsample, Al, Ti, V, Cr, Co, and Cu are instead depleted at intermediate [Ba/Fe], with the strongest depletions at $0.5 \leq$~[Ba/Fe]~$< 0.7$, ranging from $-0.05$ dex (11\sigmc) for Cr to $-0.14$ dex (11\sigmc) for V. These depletions are not observed in the MS subsample.

At high [Ba/Fe], Ti, V, and Cr are enhanced in both the RGB and MS subsamples. In the highest bin, the RGB differences are 0.08 dex (6\sigmc) for Ti, 0.21 dex (7\sigmc) for V, and 0.22 dex (19\sigmc) for Cr, and the MS differences are 0.22 dex (7\sigmc) for Ti and 0.28 dex (13\sigmc) for Cr. Zn is enhanced in all three evolutionary states, reaching 0.19 dex (9\sigmc) for RGB stars, 0.18 dex (7\sigmc) for MS stars, and 0.38 dex (5\sigmc) for HOT stars in the highest [Ba/Fe] bin. Neither enrichment mechanism is expected to produce these trends. The AGB yields of \citet{karakas2016, karakas2018} show changes of less than 0.03 dex in Ti, V, and Cr, as well as slight enhancements, rather than depletions, of Al, Ni, and Cu. The observed Zn enhancements exceed both the largest Zn enhancement in the AGB yields ($\approx$0.14 dex) and the [Zn/Fe] anomalies reported for Am/Fm stars \citep[$\lesssim$ 0.14 dex;][]{fossati2007,fossati2008,catanzaro2019}. Radiative levitation is also not expected to affect RGB and cool MS stars, which have convective envelopes that should erase levitation signatures.

In contrast, the HOT iron-peak results are broadly consistent with radiative levitation, though AGB mass transfer cannot be ruled out. Observations of Am/Fm stars show that the other iron-peak elements are usually enhanced in similar amounts to Fe, so their [X/Fe] anomalies are small, ranging from $-0.28$ to $-0.02$ dex for Mn and $-0.02$ to $+0.29$ dex for Cr \citep{fossati2007,fossati2008,gebran2010,catanzaro2019}. AGB mass transfer is expected to leave these elements similarly unchanged. Among HOT stars, we find that the Cr difference is consistent with zero in every bin. The Mn difference fluctuates near zero below [Ba/Fe]~$= 1.0$ but is negative in the three highest bins, reaching $-0.08$ dex (3.4\sigmc) and $-0.07$ dex (3.2\sigmc) in the two highest. Although this mild depletion has the sign expected for Am/Fm stars, we note that it may also arise from our matching procedure rather than true levitation of Mn, since [Mn/Fe] tends to increase with [Fe/H] in normal disk stars \citep{feltzing2007}.

The remaining elements show differences of $\lesssim$ 0.1 dex or no coherent trend across the [Ba/Fe] range.


\bsp	
\label{lastpage}
\end{document}